\documentclass[journal,tintedabstract]{labpreprint}

\usepackage{array}
\usepackage{tabularx}
\usepackage{xltabular}
\usepackage{makecell}
\usepackage{graphicx}

\newcolumntype{L}[1]{>{\raggedright\arraybackslash\hsize=#1\hsize\linewidth=\hsize}X}
\newcolumntype{R}{>{\raggedleft\arraybackslash}r}
\renewcommand{\arraystretch}{1.15}
\renewcommand{\twocolumn}[1][]{}
\renewcommand{\onecolumn}{}
\newcommand{\ethicsref}{AIG/IEC-Post BH\&R 81/03.2026-R2}

\hypersetup{pdfauthor={Naren Akash, Ratna Kumar Natta, Shriti Raj, Mohit Jain, Gaurav Mojasia, Juhi Rais, Gnapika Chowdary, Krutali Khokhar, Prateek Pareek, Kinjal Saxena, Rakesh Kalapala, D. Nageshwar Reddy},
  pdfkeywords={ambient scribes, clinical documentation, data work, multilingual clinical settings, code-mixing, deployment study, electronic health records}}

\title{Ambient Scribing as a Contrast Agent for Clinical Documentation}
\author{Naren Akash}{1}
\author{Ratna Kumar Natta}{2}
\author{Shriti Raj}{3}
\author{Mohit Jain}{4}
\author{Gaurav Mojasia}{1}
\author{Juhi Rais}{1}
\author{Gnapika Chowdary}{1}
\author{Krutali Khokhar}{1}
\author{Prateek Pareek}{1}
\author{Kinjal Saxena}{1}
\author{Rakesh Kalapala}{5}
\author{D.~Nageshwar Reddy}{5}
\affiliation{1}{Center for Artificial Intelligence and Innovation, AIG Hospitals, Hyderabad, India}
\affiliation{2}{Department of Emergency Medicine, AIG Hospitals, Hyderabad, India}
\affiliation{3}{Division of Computational Medicine, Stanford University School of Medicine, Palo Alto, CA, USA}
\affiliation{4}{Technology and Empowerment Group, Microsoft Research, Bengaluru, India}
\affiliation{5}{Department of Medical Gastroenterology, AIG Hospitals, Hyderabad, India}
\correspondence{Naren Akash, \href{mailto:naren.akash@aighospitals.com}{naren.akash@aighospitals.com}, \href{mailto:narenakash@hotmail.com}{narenakash@hotmail.com}}

\begin{document}
\begin{abstract}
AI ambient scribes transcribe the conversation between physician and patient and generate a clinical note from it. Most studies of these systems come from the United States and Europe and focus on the generated note. We investigate how an ambient scribe becomes part of the clinical documentation process in a setting with high patient volumes, multilingual and code-mixed consultations, and partly handwritten records, conditions found in many hospitals in the Global South. We developed an ambient scribe supporting eleven Indian languages and deployed it for eighteen weeks in outpatient departments of two tertiary hospitals in India, where 134 physicians recorded 8,818 consultations. We analysed usage logs and interviewed fifteen physicians, examining their accounts thematically and through an inventory of the changes they made to their practice. Like a contrast agent in medical imaging, the scribe made visible parts of the documentation process that are otherwise hard to see. Because it captured only what was said aloud, it showed how much of the note came from other sources, including silent examinations, assistants, and records that patients carried. The scribe automated one part of this process, and physicians redistributed the remaining work across people and channels. It also added work of its own, such as waiting for, checking and restructuring the draft, and the meaning of code-mixed statements could change between the conversation and the note. Physicians changed what they said aloud, when they recorded and which consultations they used the scribe for, and many of those we interviewed narrowed their use or stopped. We discuss implications for designing and evaluating ambient scribes as one part of the documentation process, including support for sources beyond the conversation, visible provenance for each statement, and evaluations that account for the work the system adds.
\end{abstract}

\maketitle

\section{Introduction}
\label{sec:1}

Physicians spend much of their working day documenting consultations. In a US study, primary care physicians spent more than half of their workday in the electronic health record (EHR)~\cite{arndt2017}. AI-powered medical scribes have emerged as a prominent approach to reducing this burden \cite{tierney2025}, with systems such as Abridge, Microsoft Dragon Copilot, and Suki increasingly adopted in clinical settings in the US and Europe \cite{nuance2023dax, suki2025}. Typical ambient scribe systems record a consultation, transcribe the conversation, and use a language model to generate a clinical note, which physicians subsequently review and revise before entering it into the EHR~\cite{alboksmaty2025,ng2025}. Studies have reported reduced documentation burden and greater clinician satisfaction with these systems, although reported time savings vary \cite{rotenstein2026,derksen2026,shah2025a,shah2025b,albrecht2025,duggan2025,stults2025,tan2026}. Recent studies of physicians' review of generated notes show that they correct factual errors, add speciality-specific details, modify the certainty or tone of statements, and reorganise the text \cite{guo2026a,vantiem2026}. Most of this research has evaluated the generated note against the recorded consultation, or measured documentation time and clinicians' satisfaction.

Yet, a clinical note is not necessarily produced from the consultation alone. Physicians may draw on physical examinations, information collected by assistants or other clinicians, existing medical records, medicines and reports brought by patients, handwritten notes and their own clinical reasoning when deciding what to document. Thus, automating the transcription and summarisation of a consultation may automate only one source of information contributing to the final note. This raises a broader HCI question: \textit{how does an ambient scribe become integrated into the larger sociotechnical process through which clinical documentation is produced?} Answering it requires examining what the system generates, what information and work remain outside the system, how physicians incorporate these sources, and where documentation work moves when one part of the process is automated.

These questions matter most where documentation is not yet fully digital. In many hospitals in the Global South, patient volumes are high, consultations are multilingual and often code-mixed, and electronic records are still being adopted. A note therefore continues to draw on paper records, assistants and earlier notes alongside the conversation. High patient volumes and short consultations are not limited to these settings. In 18 countries that together account for about half of the world's population, primary care consultations last five minutes or less on average~\cite{irving2017}. Ambient scribes are now being deployed in such settings, including India, where government efforts to digitise health records and advances in generative AI and speech recognition have enabled organisations to build documentation systems at scale~\cite{jaiswal2026}. Yet HCI research has paid comparatively little attention to the everyday use of ambient scribes in these settings.

We studied two tertiary hospitals in urban India, which together see about 3,500 outpatients a day and still document most outpatient consultations by hand. Ambient scribing assumes that a clinical note can be produced from the recorded conversation, and in such a setting that assumption is least likely to hold. We therefore treat the scribe as a contrast agent. In medical imaging, a contrast agent makes structures visible because it behaves differently from the tissue around them. Much of the work that sustains a practice goes unseen~\cite{star1999,suchman1995}, and infrastructure becomes visible when it breaks down~\cite{star1996,star1999infra,bowker1999}. Disrupting routine practice has long been used to reveal what that practice takes for granted~\cite{garfinkel1967}. Because the scribe took up only what was spoken, deploying it in a setting that places heavy demands on documentation works as a stress test that could make visible the parts of the documentation process it could not reach. The choice of setting follows the logic of purposeful selection of information-rich cases~\cite{patton2015}.

To investigate this, we built an ambient scribe system for these hospitals, because the commercial scribes we tested in their outpatient clinics did not meet their requirements. It supports eleven Indian languages and English, including code-mixed conversations, handles background noise and interruptions, and enables physicians to edit generated notes using voice. We deployed it in both hospitals for eighteen weeks. The system was available to 134 physicians across eighteen superspecialities, who recorded 8,818 consultations, and 29 of them used it regularly. Following the deployment, we interviewed fifteen physicians across eight specialities about how they had documented before the system was introduced, how they used it, and how they managed documentation work that remained outside it.

We address three research questions.

\textbf{RQ1.} How does an ambient scribe change the work of producing clinical documentation?

\textbf{RQ2.} What does producing a clinical note require beyond what an ambient scribe captures?

\textbf{RQ3.} How do physicians reorganise their documentation around an ambient scribe?

Our main findings were as follows. The scribe automated only one source of the note and added work of its own, such as waiting for, checking and restructuring the draft (RQ1). Notes still drew on examinations, assistants and records that patients carried, which the scribe did not hear (RQ2). Physicians changed what they said aloud, when they recorded and which consultations they used the scribe for, and seven of the fifteen had stopped using it (RQ3).

This paper makes three contributions to HCI research on clinical documentation. First, it gives an account of the documentation process around an ambient scribe in routine outpatient care, in a setting that HCI has studied relatively little, over eighteen weeks, including the work the scribe added and the work that remained outside it. Second, it compares this account with studies of ambient scribes in other settings, and separates what belongs to ambient scribing in general and to this setting. Third, it draws implications for designing and evaluating ambient documentation systems as part of the documentation process in which they are used.

\section{Related Work}
\label{sec:2}

\subsection{Ambient scribes in use}
\label{sec:2.1}

 Ambient scribes are now used at scale, although empirical study of their use remains limited. A longitudinal study across five academic health systems in the United States followed 8,581 ambulatory clinicians, 1,809 of whom adopted a scribe \cite{rotenstein2026}. A survey of UK general practitioners found 40\% using one \cite{derksen2026}, and one health system reported over 2.5 million uses in its first year \cite{tierney2025}.

The time savings are harder to compare, because studies measure different quantities over different windows. The multisite study found modest reductions in record time, largest among frequent users \cite{rotenstein2026}. A prospective before-and-after study of 535 consultations in Dutch general practice measured 42.7 seconds less documentation time per consultation \cite{vanlinschoten2026}. In a randomised trial of two commercial scribes, one cut time in note by 9.5\% against usual care and the other produced no significant reduction \cite{lukac2025}. Other studies report savings in record time~\cite{owens2024,olson2025,tierney2024} or none~\cite{haberle2024}. Reviews report reduced burden alongside frequent omissions and occasional clinically significant fabrications \cite{razaghi2026,sasseville2025}, usability barriers such as frequent errors, long notes and poor integration with the record~\cite{atiku2026}, and self-reported documentation time falling even as notes grew longer~\cite{kanaparthy2025}.

\subsection{Clinical documentation work}
\label{sec:2.2}

Clinical documentation serves several purposes beyond recording what happened in the consultation. The next clinician reads the note and uses it in the care that follows \cite{berg1999}. The note also has to work for more than one reader, including the clinician who wrote it, the colleague who takes the patient over, and whoever later audits or bills for the encounter \cite{bossen2014}. Producing it means bringing together results, previous notes and information from the current consultation \cite{mamykina2012}. Some of that information has to enter the record as a coded value, because codes support searching and ordering, while other information is written as prose that can carry detail and uncertainty a coded field cannot \cite{rosenbloom2011}.

Documentation work is also distributed across people and tools. Human scribes have long been employed for this purpose, with a review reporting improved throughput and clinician satisfaction~\cite{shultz2015}. Clinicians also keep their own records alongside the official one \cite{fitzpatrick2004}. When the electronic record does not support what they need to record, they work around it. Direct observation in eleven primary care clinics found clinicians using paper and the computer in ways the designers had not intended. In some cases the interface offered no way to enter what the clinician wanted to record \cite{flanagan2013,blijleven2022}. Studies of one emergency department's transition to an electronic record found the same. Doctors carried paper notes to the bedside because the record could not be filled in there; the authors treated these adaptations as part of the design work of using the new system~\cite{park2012,park2012ijmi}. Clinicians in the same setting kept informal documents alongside the record to hold information until there was time to enter it, to condense it, and to carry forward what still had to be done, none of which the record supported~\cite{park2013}.

\subsection{Clinical documentation as data work}
\label{sec:2.dw}

Research in CSCW and HCI describes much of this effort as data work, the work of producing, maintaining and using data within organisations~\cite{bossen2019,pine2022}. Data work has been described along three dimensions, registering information so that it is meaningful for later use, organising data and moving it between departments and systems, and attending to the people the data concern~\cite{moller2020}. Much of this work falls to roles that have grown up around the clinician, such as clinical documentation specialists and medical coders, who translate the clinician's record into the codes the institution needs~\cite{bossen2023}, and medical scribes~\cite{bossen2019scribes}. Recent studies follow data work into the handling of patient messages~\cite{rule2025}, the management of primary care~\cite{raphaug2025} and the development of clinical AI~\cite{yao2026}.

Data work also involves deciding what not to record, and for whom. Direct service providers write case notes knowing that they can be audited, subpoenaed or repurposed, and their resistance to digital documentation is often strategic and protective~\cite{head2026}. Organisations supporting refugees at the United States--Mexico border keep their data in separate systems to protect privacy, a practice described as infrastructural activism~\cite{darian2025}. Data also serve different stakeholders differently, and information systems may need to keep the context in which data were produced~\cite{darian2023,bopp2023}. In a study of an AI scribe for in-home care of older adults in South Korea, the recording acquired an authority over the social workers' own observations~\cite{joung2026}. These studies examine data work where the record and the roles around it are established, whereas ambient scribing brings AI into the production of the note itself.

\subsection{Studies of the generated note}
\label{sec:2.3}

Before ambient scribes entered routine use, a simulation study with twenty primary care physicians and four residents examined how physicians responded to generated notes of differing quality, and concluded that the language technology of the time made such systems impractical in clinical use~\cite{li2021}. Across 200 paired drafts and final notes from 33 specialities, the most frequent edits concerned clinical facts such as orders, symptoms, medications and diagnoses~\cite{guo2026a}. Clinicians also added hedging more often than they removed it, so final notes expressed more uncertainty than the drafts~\cite{zhou2026}. Generated drafts also did not always fit the purpose of each section. In interviews across a pilot and an enterprise rollout, participants said the history section came out too long, the assessment and plan too thin, the formatting unfamiliar, and their own voice lost, and described new work to reconcile the two \cite{vantiem2026}. A companion interview study with 30 clinicians asked why those edits were made. Clinicians described editing for clinical accuracy and speciality-specific precision, to reduce medico-legal risk, and to meet billing and coding standards. They reported transcription errors, speech attributed to the wrong speaker and missing clinical detail. The same study reports clinicians changing how they speak so that the system captures more reliably, saying which side they mean when a patient gestures, narrating an examination as they perform it, and putting words to findings they would otherwise leave unspoken \cite{guo2026b}.

Some studies have compared generated notes with the consultation itself. Almost all general practitioners in one prospective study reported that the physical examination was not correctly summarised and typed that section manually, and notes were longer under the scribe but contained fewer symptoms and measurements \cite{vanlinschoten2026}. In one comparison of eleven commercial scribes with eighteen clinicians on five recorded primary care cases, blinded raters scored the clinicians' notes higher on every case, most widely when background noise was present \cite{reddy2026}. These studies can identify information the system captured incorrectly, information clinicians added after generation, and changes clinicians made to improve what the system produced. They cannot identify information that never entered the recording.

\subsection{\texorpdfstring{Ambient scribes in multilingual settings}{Ambient scribes in multilingual settings}}
\label{sec:2.4}

Most evidence on ambient scribes comes from outpatient consultations held in one working language, and the clinicians in these settings already use an electronic health record in routine care. Summary quality fell when consultations involved additional participants, multiple complaints, telephone calls or language switching~\cite{vanlinschoten2026}. A systematic review of clinical documentation research in CHI and CSCW found much of that empirical work situated in US clinical settings \cite{zakreuskaya2026}.

Studies of ambient scribes in multilingual consultations have been of two types (Table~\ref{tab:multilingual}). The first evaluates the system's output in simulated consultations. The second studies the scribe in actual clinical care and has focused on two measures often used to judge scribes, the accuracy of the note and the time spent on documentation. In one Singapore study, accuracy fell sharply when a consultation moved from English into Mandarin or Hokkien~\cite{shankar2026}. Most studies in actual care are small or not yet peer reviewed, and none was conducted in an Indian language.

\begin{table}[!htbp]
\caption{Studies of ambient scribes in multilingual or non-English settings, grouped by whether they used simulated consultations or consultations in actual clinical care, with this study for comparison. Most measure the note itself or the time spent on it.}
\label{tab:multilingual}
\footnotesize

\renewcommand{\arraystretch}{1.12}
\begin{tabularx}{\linewidth}{@{}>{\raggedright\arraybackslash}p{0.15\linewidth} >{\raggedright\arraybackslash}p{0.22\linewidth} >{\raggedright\arraybackslash}p{0.19\linewidth} >{\raggedright\arraybackslash}X@{}}
\toprule
\textbf{Country} & \textbf{Languages} & \textbf{Data} & \textbf{Focus of evaluation} \\
\midrule
\multicolumn{4}{@{}l}{\textit{Simulated consultations}} \\
\midrule
USA~\cite{rabotin2026} & English, Spanish (through an interpreter) & 5 scripted consultations & Interpreter errors carried into the note \\
USA~\cite{hu2026} & Mandarin--English, Spanish--English (code-mixed) & 24 reenacted consultations & Transcription errors at language switches \\
Netherlands~\cite{hoekman2026} & Dutch, Gronings dialect & 10 scripted consultations & Note quality, rated by clinicians \\
Switzerland~\cite{gladysz2026} & Swiss German, German, Italian & 12 simulated consultations & Documentation time and note quality \\
\midrule
\multicolumn{4}{@{}l}{\textit{Actual clinical care}} \\
\midrule
Saudi Arabia~\cite{sahl2026} & Arabic, English & 55 consultations & Note quality, rated by clinicians \\
Singapore~\cite{tan2026} & English, Mandarin, Malay & 78 consultations & Documentation time and eye contact \\
Singapore~\cite{shankar2026} & English, Mandarin, Hokkien, others & 28 clinician interviews & Clinicians' experience of the scribe \\
Spain~\cite{fustercasanovas2026} & Catalan, Spanish (code-mixed) & 444 consultations & Satisfaction, review time and errors in the note \\
USA~\cite{rodriguez2026} & English, other preferred languages & Health-record data & Same-day completion of the note \\
USA~\cite{aldis2026} & English, other languages & 54,160 consultations & Proportion of the note left unedited \\
\midrule
\textbf{India (this study)} & 11 Indian languages, English (code-mixed) & 8,818 consultations; 15 physician interviews & Documentation process around the scribe: sources of the note, division of work, changes in practice \\
\addlinespace[2pt]
\bottomrule[0.9pt]
\end{tabularx}
\end{table}

Clinical AI deployments outside ambient scribing, including two built for multilingual clinical use in India~\cite{ramjee2025a,ramjee2025b}, have also required adaptation to local language, institutional, task and domain conditions, which took substantial human work~\cite{dennison2026}. In Pakistan, clinicians dictated histories in Urdu, English or both into structured maternal-care records, and the evaluation concerned recognition accuracy, record correctness and usability~\cite{mustafa2026}.

Both types of study treat the recorded conversation as the source of the note. Measures of accuracy judge the note against what the audio contains, and measures of time show how long documentation took without showing how the work around the scribe changed. A note often draws on examination findings, earlier records and the work of other people involved in documentation, much of which is never spoken aloud~\cite{vantiem2026} (Section~\ref{sec:2.2}). How the documentation process supplies these parts of the note, and how that process changes when a scribe is introduced, remains largely unexamined. We study this process in routine care in two hospitals in India, where speech often moved between languages within a sentence.

\section{Method}
\label{sec:4}

\label{sec:4.1}
This is a qualitative study of documentation during a deployment, in real consultations at two tertiary hospitals. We examined how information moved from the consultation into the note, what physicians did when the system could or could not provide what the note required, and what work remained around the generated note. Our evidence is a set of interviews with fifteen consultant physicians who had used the system, in which we asked how they documented, what the system did, and what they had changed. From the same interviews we built an inventory of the changes physicians described making in response to the system, and Section~\ref{sec:4.5} describes how. We were also running the deployment. Members of the implementation team, including the first author, visited outpatient clinics during sessions to support physicians, and team members and physicians reported problems to the first author through the team's group chat. These observations were not recorded as field notes and are not part of our data. They informed the interview guide and allowed us to check physicians' accounts of how the system behaved, for example printing failures and delays in generating the note. We are separately auditing the notes the system produced against their source audio. Because the audio is that audit's reference, information that was never spoken cannot register there as an omission.

\subsection{The hospitals}
\label{sec:3}
\label{sec:3.1}

 The deployment took place in the outpatient departments of two tertiary hospitals, of about 800 and 300 beds and with residency training programmes, in the same hospital system in a large Indian city, across eighteen superspecialities. Together they see about 3,500 outpatients a day. Patients are referred from most states of India and from neighbouring countries, so a clinic on any given day may bring together people from several linguistic regions. Consultations ran in eleven Indian languages and English. Physicians work in whichever language they share with the patient, most often Telugu, Hindi or English, and switch between two of them within a consultation as a matter of course. Otherwise, they work through an interpreter or a family member. This happens most often with Bengali, which many patients speak and few of the physicians we interviewed do. Physicians see between roughly twenty and seventy patients in a day, depending on speciality and day of the week. Some work with physician assistants, who are not doctors, and some with residents or fellows. These colleagues take histories, enter data and prepare the patient record, and in some departments they sit in on the consultation and enter findings as the examination proceeds. Prescriptions are printed and handed to the patient before they leave the room.

\begin{figure}[!htbp]
\centering
\includegraphics[width=\columnwidth,height=0.85\textheight,keepaspectratio]{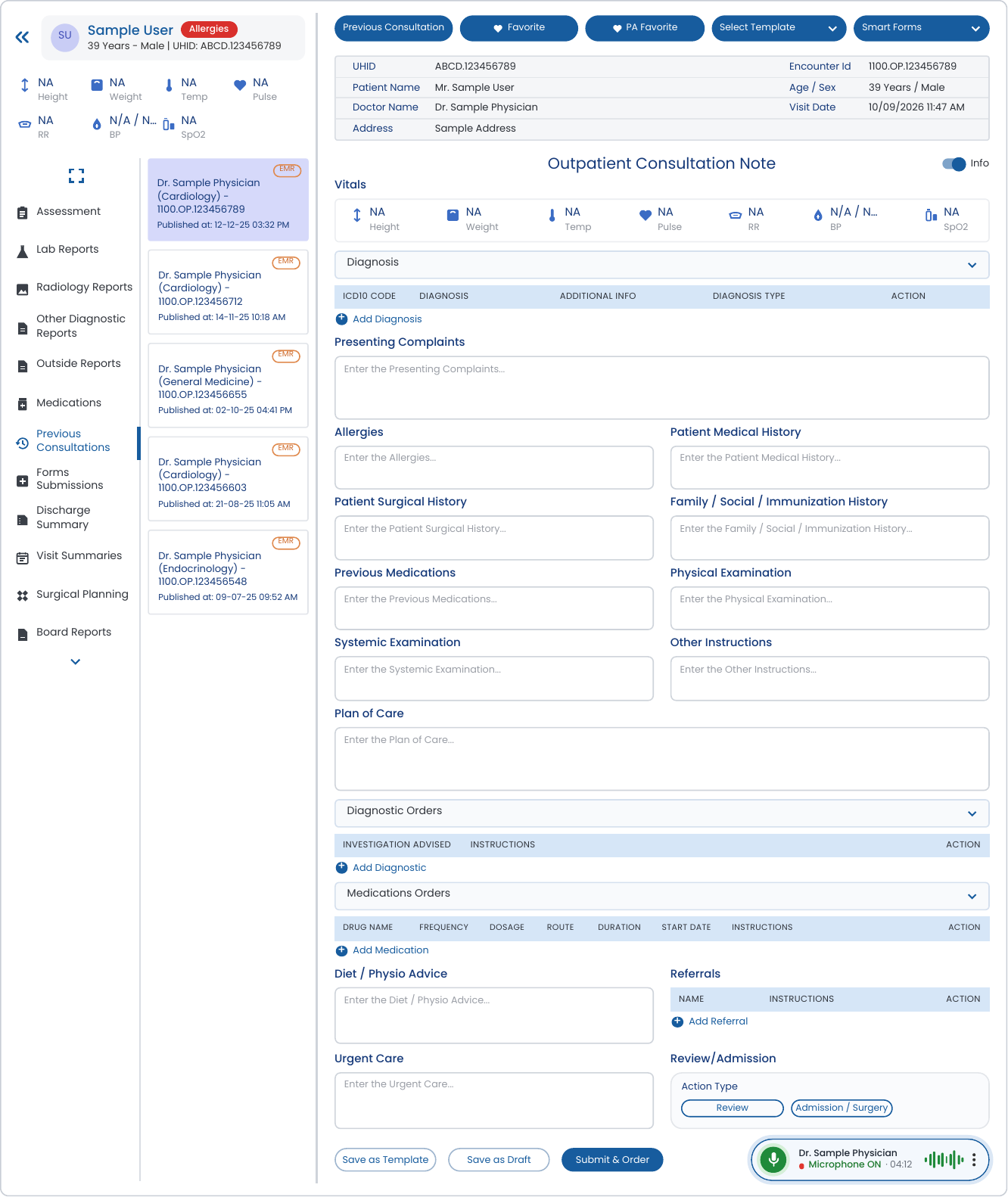}
\caption{The outpatient note in the electronic record, shown empty. The note is
divided into named sections, thirteen of which the system writes into. Some take
free text, while diagnoses, investigation orders, medication orders and referrals
require an entry from one of the hospital's master lists. The microphone control is at
the bottom right.}
\label{fig:interface}
\end{figure}

\subsection{The electronic record}
\label{sec:3.2}

The hospital runs an electronic medical record in which the outpatient note is divided into named sections, thirteen of which are open to the scribe system (Figure~\ref{fig:interface}). These cover presenting complaints, past medical history, past surgical history, family, social and immunisation history, physical examination, systemic examination, diagnosis, investigation orders, past medications, medication orders, plan of care, diet and physiotherapy advice, and referrals. Some sections take free text. Others require an entry from one of the hospital's master lists, the coded lists of diagnoses, medications and investigations that an entry must match. A diagnosis has to map to an ICD code, a medication to an item in the drug formulary, and an investigation to an order code. Physicians working in the electronic record commonly use saved templates and carry previous notes forward for review patients. Most outpatient consultations across the hospitals are still documented by hand, although this varies by department. The departments where we deployed and interviewed are among those that use the electronic record most.

\subsection{The ambient scribe system}
\label{sec:3.3}

 It runs in two stages. Automatic speech recognition handles eleven Indian languages and English, and speech that switches between them; a language model then produces structured note content from the transcript. It is embedded in the electronic record and writes into those thirteen sections and does not produce one block of text. It decides which section each piece of generated content goes to, and physicians could turn off sections they did not need. Every section is generated from the same recording, and the system had no access to what an assistant had entered, to a previous note, to a report the patient brought, or to the physician's own examination. The hospital's quality and clinical administration teams cleared it for use before deployment.

The physician starts and stops the recording. The workstation microphone captures the audio, and physicians could request a dedicated microphone for their main consultation room where the workstation microphone did not reach the patient. Generation runs after the recording stops and usually takes about twenty seconds, although some requests took considerably longer. An introductory session in April 2025 was followed by two weeks of training, and every physician in the outpatient departments was given access. Over the eighteen weeks reported here, 134 physicians across eighteen superspecialities recorded 8,818 consultations between them. Twenty-nine physicians used the system in at least 100 consultations each and together accounted for about 80\% of the total; we refer to them as regular users. The threshold follows a large ambient-scribe rollout in the United States, where 968 of 3,442 physicians used the scribe in more than 100 encounters within its first ten weeks~\cite{tierney2024}, and where the top third of users accounted for 89\% of use over the first year~\cite{tierney2025}. The other 105 physicians used the system less, more than half of them in fewer than ten consultations. Monthly use rose from about 1,700 consultations in May to about 3,200 in July and fell to about 2,100 in August, with between 68 and 87 physicians using the system in any month. Use was voluntary, and physicians could continue documenting as they had before.

\subsection{Participants}
\label{sec:4.2}

Fifteen physicians took part, from practices ranging from general internal medicine to narrower subspecialities. In November 2025, we used purposive sampling to span medical and surgical specialities and different levels of system use~\cite{patton2015}. Members of the implementation team, who had worked with physicians during the deployment, identified 39 physicians from 14 departments using the usage logs and their knowledge of each department, and invited them through a broadcast message advertising the study. Use of the system was largely similar among the consultants of a department. Twenty agreed, and fifteen were available for interview in December 2025. Participation was voluntary and unpaid. Because the team that supported the system issued the invitations, physicians may have been reluctant to criticise it (Section~\ref{sec:4.8}). We judged the sample adequate by its information power, because the study had a focused aim and every participant had used the scribe in their own consultations~\cite{malterud2016}. Few new codes emerged after the tenth interview. We report this only as an observation, since reflexive thematic analysis does not use saturation to set sample size~\cite{braun2021}.

At the time of interview, three physicians were still using the system, five had narrowed their use and seven had stopped. Table~\ref{tab:participants} describes each physician. Before the scribe, ten documented in the electronic record, four combined it with paper and one documented mostly on paper, so participants relied on paper less than the hospitals as a whole.

\begin{table}[!htbp]
\centering
\caption{Interview participants (N=15), drawn from a deployment in which 134 physicians across eighteen superspecialities used the system. Use is the number of consultations recorded with the system over the eighteen weeks, given in bands to protect anonymity. Prior voice-based documentation refers to experience before this deployment. Years in practice are approximate, counted from the medical degree. EHR is the hospital electronic health record.}
\label{tab:participants}
\footnotesize
\begin{tabularx}{\linewidth}{@{}L{0.33}L{1.22}L{0.9}L{0.8}L{0.55}L{1.3}L{1.55}L{1.35}@{}}
\toprule
 & \textbf{Speciality} & \textbf{Use} & \textbf{\makecell[tl]{Status at\\interview}} & \textbf{\makecell[tl]{Years in\\practice}} & \textbf{Documentation before the scribe} & \textbf{Languages in consultations} & \textbf{Prior voice-based documentation} \\
\midrule
P1 & Neurosurgery & 10--99 & Narrowed & 13 & Typed in the EHR & English, Hindi, Telugu & Dictaphone \\
P2 & Dermatology & Under 10 & Stopped & 19 & Typed in the EHR & Bengali, English, Hindi, Telugu & None \\
P3 & Pulmonology & 10--99 & Stopped & 12 & EHR and paper & Bengali, English, Hindi, Telugu & None \\
P4 & Cardiology & 10--99 & Narrowed & 22 & Typed in the EHR & English, Hindi, Telugu & None \\
P5 & Pulmonology & 10--99 & Stopped & 15 & Typed in the EHR & English, Hindi, Telugu & None \\
P6 & Orthopaedics & 100 or more & Narrowed & 24 & EHR, entered by an assistant & English, Hindi, Marathi, Telugu & None \\
P7 & Orthopaedics & 10--99 & Still using & 13 & EHR and paper & English, Hindi, Telugu & None \\
P8 & Endocrinology & Under 10 & Stopped & 13 & EHR and paper & English, Hindi, Telugu & Commercial ambient scribe \\
P9 & Internal medicine & 10--99 & Still using & 13 & Typed in the EHR & English, Hindi, Marathi, Telugu & Trial of an AI scribe in an emergency department \\
P10 & Cardiology & 10--99 & Narrowed & 22 & Typed in the EHR & English, Hindi, Kannada, Marathi, Telugu & Dictation to a transcriptionist \\
P11 & Internal medicine & 10--99 & Stopped & 15 & Typed in the EHR & English, Hindi, Telugu & None \\
P12 & Surgical gastroenterology & 100 or more & Still using & 12 & EHR and paper & English, Hindi, Telugu & None \\
P13 & Orthopaedics & 100 or more & Stopped & 25 & EHR templates & English, Hindi, Telugu & Voice dictation, in the United States \\
P14 & Neurosurgery & 10--99 & Stopped & 13 & Mostly paper & English, Hindi, Telugu & None \\
P15 & Cardiology & 100 or more & Narrowed & 17 & EHR, after the consultation & English, Hindi, Telugu & None \\
\bottomrule
\end{tabularx}
\end{table}

\subsection{Interviews and transcription}
\label{sec:4.3}

The first author conducted the interviews\ in person at the hospital\ in December 2025, following a semi-structured guide reproduced in Appendix~\ref{app:guide}. Interviews lasted about 30 minutes on average. We audio-recorded each interview with the participant's consent. Participants spoke in English, switching to other languages only when quoting a patient's words. We transcribed the recordings with Apple's built-in transcription, Google's Chirp and Sarvam, and combined the three outputs into a master transcript with speaker turns and timestamps, reconciling the points where the systems disagreed. We cleaned the master transcript with a large language model, and the first author reviewed each cleaned transcript. The corpus comprises 1,343 physician turns and approximately 32,000 words of physician speech. We checked the quotations used in the paper against the audio.

\subsection{Thematic analysis}
\label{sec:4.4}

We analysed the data in two phases~\cite{saldana2016}. The first was a reflexive thematic analysis of the interviews, which examined how physicians produced the note and why they worked with or around the system as they did. The second, the adaptation inventory (Section~\ref{sec:4.5}), recorded what physicians changed. Reflexive thematic analysis suits our aim, an interpretive account of documentation practice drawn from physicians' own descriptions. It also treats the researchers' interpretation as part of the analysis, which is appropriate for a study conducted by the team that built and deployed the system (Section~\ref{sec:4.8}).

We followed Braun and Clarke's approach to reflexive thematic analysis~\cite{braun2019,braun2021}. The first author read each transcript in full, wrote a memo on it, and then coded the transcripts inductively. In the first round, we used in vivo codes, which keep the physicians' own words~\cite{saldana2016}. Where the existing codes did not cover a practice, such as switching languages within a sentence or seeing a high volume of patients, the first author added a code. In the second round, we grouped the codes into the ten categories shown in Appendix~\ref{app:codebook} and developed the themes from them. The first author discussed the codes and candidate themes with two co-authors, checked each theme against the full corpus, and revised or dropped themes the transcripts did not support. We did not measure agreement between analysts, because in reflexive thematic analysis themes are developed through interpretation and are not applied as fixed labels~\cite{braun2019}. We used negative case analysis to search the corpus for accounts that challenged emerging interpretations, and we report these accounts alongside the themes they qualify.

\subsection{The adaptation inventory}
\label{sec:4.5}

In the second phase, we compiled an inventory of adaptations separately from the thematic analysis, so that our interpretation of the changes did not determine which changes we counted. We defined an adaptation as any deliberate change in clinical practice, speech, encounter structure, or system use made in response to the documentation system. The definition does not assume that a change improved documentation. We classified behaviours by what physicians described doing, without judging what those changes achieved, which corresponds to process coding~\cite{saldana2016}.

One author read the corpus and extracted candidate behaviours, recording the transcript turn at which each was described. A second author, who could see the first pass, worked through each candidate, opening the transcript at each cited turn to confirm the behaviour before classifying it. They added cases the first pass had missed and searched for behaviours that would contradict the emerging account. We resolved disagreements by returning to the transcript and the shared definition. We did not calculate inter-rater agreement, because the inventory is a descriptive aid and does not measure reliability. This process yielded 66 candidate behaviours. Four were not linked to the system, three of them practices of documenting after the consultation that predated the deployment, and a further seven could not be decided either way. We kept these rows in the table but excluded them from the count, leaving 55 system-linked changes. Both authors also recorded which part of the note each behaviour concerned, which surfaced the pattern reported in Section~\ref{sec:5.4.e}. The inventory records changes physicians described making and does not estimate how often those changes occurred in consultations.

\subsection{Ethics and data governance}
\label{sec:4.6}

The institutional ethics committee approved the retrospective analysis of the deployment data and interviews, and their use for quality improvement and publication (approval reference \ethicsref). Recording was covered by the consent patients provided when they registered for the consultation, for the collection and use of personal data, and patients could opt out at that point. Physicians consented separately to the research interviews. We de-identified the audio before analysis and held recordings and transcripts on institutional infrastructure. Participants are identified by number and speciality, and we excluded quotations that could identify a physician or a patient.

\subsection{Positionality}
\label{sec:4.8}

Authors held different roles in the deployment, including hospital leadership, implementation, technical development, and HCI research. One author is a clinical informatics researcher in the United States, and that perspective informed how we read the deployment against practice elsewhere. The other authors are based in India. These roles also meant that participants were describing a system built and deployed by the same people conducting the interviews. We did not use an independent interviewer.
Before each interview, we told participants that we were not evaluating the system's performance and that we wanted to understand how documentation worked so that systems like it could be built better. We also told them that their answers would not be shared outside the research team. We asked them explicitly to say what had not worked. Some physicians were openly critical, including physicians who had stopped using the system. We entered the analysis expecting adaptations to divide into those that narrowed what the system heard and those that widened it, and abandoned that distinction because the practices physicians described did not sort into it.
\section{Findings}
\label{sec:5}

Sections~\ref{sec:F1} and~\ref{sec:F2} report the themes from the interviews, and Section~\ref{sec:5.4} draws on the adaptation inventory compiled from the same interviews.

\subsection{Documentation work after generation}
\label{sec:F1}
\label{sec:5.6}

\subsubsection{Verifying and restructuring the generated note}
\label{sec:5.6.a}
 After the consultation, physicians used the generated note as a draft for the record. They had to read it and correct what was wrong. The system did save typing time, and how much depended on the length of the consultation. P9 saved five to seven minutes on a twenty-five minute consultation and nothing at all on a five-minute one, so the benefit went to the long cases. Editing meant reading the whole note and then working through it again, so what P9 no longer spent on typing went into reading instead. P6 said it was easier to start with a clean page than to correct text that was already there.

Once the note was generated, P7 had to edit it and then recheck it, with the patient still in the room. P5 described a general examination finding that had been filed under complaints, and moved it by selecting it and pasting it into the right section. P9 wanted the note laid out differently from the way the system arranged it, so it had to be edited again before the patient could be given a printout.

P6 read an assistant's note loosely but checked the generated note comma by comma, because the note is a medico-legal document. P12 checked it before saving because the patient would carry it out of the room.

\subsubsection{Converting generated text into coded entries}
\label{sec:5.5}
 A physician writing the note themselves can name a drug in any form, but the medication order has to match an item the hospital stocks, at a dose and a route the field will accept. P1 dictated medications and found that the system acknowledged them without entering them into the medication column. P3 tells patients how many puffs of an inhaler to take, which is how the dose is spoken and how the patient will use it, and the system did not map that onto what the field expects. P2 found topical medications appearing as oral and oral as topical, and said they had to correct these every time. The same problem appeared in the diagnosis. P15 said there was \textit{``nothing in the ICD code''} for a type A presentation or for paraesthesia of the right lower limb, and that they could not enter what they needed. P4 said the guidelines require ICD codes and that changing them causes problems. The generated text could be clinically correct and still not produce the entry the record required.

\subsubsection{Waiting for generation within the consultation}
\label{sec:5.6.b}
 In this system, the note was generated only after the physician stopped the recording, so physician and patient waited for it at the end of the consultation. P7 waited two or three minutes with the patient after the conversation had ended, and filled the time by asking questions that had no clinical reason to be asked then. P7 called it an awkward moment. The patient does not know what the physician is doing, and expects a prescription now that the conversation is over, so both of them wait. P6 reported waits of ten to twenty seconds for shorter cases and said they had to watch the output when processing took longer. P12 considered ten seconds acceptable and twenty seconds a little too long.

\subsubsection{Time relative to consultation type and prior practice}
\label{sec:5.1.c}
 Physicians found the scribe more useful for some consultations than others. P4 used it for routine cardiology consultations, where the documentation was straightforward. P15 found it useful for follow-up patients and pre-operative clearances, which produced a short note, while first-time consultations were more difficult. At follow-up, P11 said the past history and past surgical history had been taken at the previous visit, so the consultation only had to establish what had changed. P7 captured the same difference: \textit{``I don't need his entire history again.''} P10 said that a ten-minute history would usually become two or three relevant sentences in the note, and that this was enough. P10 also said it did a decent job of classifying a history into presenting symptoms, past history and surgical history, and of separating them. The generated note also preserved information that physicians might otherwise have lost. P9 described a patient mentioning a drug in the middle of a three-year history and said they might have forgotten to document it by the end, whereas the generated note kept the information available to pick up.

The usefulness of the scribe depended on the documentation practice it replaced. Several physicians found that it added time to documentation they could already complete in a few minutes. P10 could summarise a ten-minute consultation in under a minute and type it in about thirty seconds. P12 could type a note in three to four minutes and found the scribe slower because it required speaking, waiting, and reading the generated note. P5, working from saved preferences, estimated three to five minutes for typing against seven to ten minutes for editing the generated note. P8 finished a consultation in about five minutes without the system and needed fifteen to twenty minutes with it. At forty to fifty patients a day, P8 estimated that the additional time meant seeing three or four fewer patients. P8 had used a commercial ambient scribe before this one but stopped because it was more complicated and produced more sections to correct. P3 first said the system saved time, then said that once the output needed correcting it was costing more. P14 usually wrote the note by hand in five to ten minutes and produced a generated note in about two, although printing then took another ten to fifteen. The form of the generated note also limited its use. This system produced continuous prose, while physicians wrote in points and had little time to read a long note before the next patient. P11 said the intention and the plan were good and the problem was with the execution. P3, P7, and P12 each said they would use it more if the generated note improved.

\textit{The generated note did not end the physician's documentation work. Physicians checked and rearranged it, converted its text into entries the record would accept, and waited for it in the patient's presence. The system saved time in long consultations and for physicians who had written their notes by hand, and it added time for physicians who already typed their notes quickly.}

\subsection{Sources of the note beyond the recorded conversation}
\label{sec:F2}
\label{sec:5.2}
\label{sec:5.1} Physicians' accounts of how they documented before the deployment, and of what the note required, show the sources from which the note was assembled.

\subsubsection{Distributed production of the note before deployment}
\label{sec:5.1.a}

Physicians described documenting under considerable time pressure.
P13 had practised in the United States and the United Kingdom, and said the most important difference was the number of patients. There, the list was fixed in advance and the clinic ran for that period, so the physician's time was protected. In India, they saw sixty to seventy patients a day, arriving through the day, and said documentation stayed adequate only to about thirty-five. Under that pressure, physicians used several ways to produce a note. Some typed it themselves, and P12 described typing as the simplest option. Others, including P8, handed the work to a physician assistant who helped collect and enter patient information. P15 stopped typing and passed the documentation to a physician assistant once the clinic exceeded thirty or forty patients. Others wrote on paper during the consultation and entered it into the record afterwards, either themselves or through an assistant. The setting also mattered. P12 saw patients near the operating theatre between procedures, where the electronic record was unavailable and the note had to be handwritten or quickly typed. Residents and junior doctors also contributed to documentation. Some began the consultation in the same room before the physician continued it, while in other cases a resident began in one room while the physician worked in another.

 Physicians described writing in note form across these workflows. P11 recorded points, not full sentences, when writing by hand. P12 said a consultation covering eleven points would be typed as about five lines. P2 entered previous medications as three bullet points. P12 also said a long note slowed the next consultation because whoever picked the patient up had to read through the whole account again. Physicians often started from information already in the electronic record. P13 copied the previous note forward for follow-up patients, P15 kept two templates, P11 carried the past history forward from the previous consultation, and P5 worked from saved preferences that could be applied in a few clicks. The note could also begin with information collected by other people. P8's assistants took the family and personal history before the patient reached the room, and P8 asked about what they had missed. Some patients brought material into the consultation. P9 described patients arriving with multiple files. Printed reports and handwritten documents remained outside the electronic record, and physicians read them and entered only the details the note required.

Physicians also assembled the information before entering it into the note. P4 went through various reports and then wrote the summary after the consultation when the history was long or the case was complicated. P9 waited until the history and examination were finished before starting documentation. P1 described preparing the case in their mind after taking the history and examining the patient. P15 deferred typing for a different reason. Typing while the patient was still talking left the patient dissatisfied, so P15 listened first and typed afterwards. When patients mixed past and present history, P9 decided whether each piece belonged in past history, present history, or both, and moved it accordingly.

\subsubsection{Information the note required that was not spoken}
\label{sec:5.2.a}
 Besides what was said in the room, the note drew on the examination, on information from other staff, on physical records, and on the physician's own typing\ (Table~\ref{tab:material}). Physicians did not routinely narrate what they found on examination. When a patient's left triceps was graded four out of five, P1 told the patient that the muscle was weak but typed the grade into the record or wrote it by hand from the examination. The grade mattered because deficits and pertinent negatives had to be established before and after surgery. P6 described the same pattern in orthopaedics, where assistants watched the physician's gestures and the patient's movements and entered findings as the examination unfolded. \textit{``I don't have to say it out loud,''} P6 said. P14 described the problem in neurosurgery. Only positive findings were spoken, while the note had to record every system, both sides, and limb power and tone. Most of those entries were normal, and none of them was said aloud. The examination produced information for the note without producing speech the scribe could use. The examination also often took place away from the workstation microphone\ (Section~\ref{sec:3.3}). P3 said that when they moved to the patient, especially a patient in a wheelchair, the examination was not recorded at that distance. P11 also asked whether an attendant talking at the same time as the patient affected what the system produced. Other parts of the note came from people and objects in the room. P8's assistants had already entered the family and personal history, so none of it passed through the room while the system was recording. Some patients brought material with them that had to be read, since it could not be heard. P15 described handwritten prescriptions carrying brand names they did not recognise, and said they had to search for the drug before entering it. P12 described a patient producing \textit{``one more file''} partway through an answer, which the physician read while the consultation carried on.

\begin{table}[!htbp]
\centering
\small
\caption{Material that went into the outpatient note during the deployment, examples of how it reached the physician, whether it was available to ambient capture, and what physicians did in response. The final two rows describe spoken material that required a decision about whether or how it entered the note.}
\label{tab:material}
\begin{tabularx}{\linewidth}{@{}L{0.8}L{1.05}L{0.6}L{1.55}@{}}
\toprule
\textbf{Material the note needed} & \textbf{Examples of how it reached the physician} & \textbf{Available to ambient capture} & \textbf{What the physician did} \\
\midrule
Examination findings & Performed, not necessarily narrated & Inconsistently & Supplied separately, or spoken aloud for capture \\
Family and personal history & Assistant, before or during the consultation & Inconsistently & Entered by the assistant, or captured during the consultation \\
History across a language barrier & Patient, relative, or hospital translator & Inconsistently & Used the captured account, which sometimes gave access to a language the physician could not follow \\
Previous medications & Strips, bottles, brand names & Inconsistently & Reserved the microphone for them \\
Prior investigations & Reports brought to the visit & Inconsistently & Read and interpreted, or discussed for capture \\
Investigation specifications & Physician's decision, sometimes unvoiced & Inconsistently & Dictated or typed afterwards, or spoken for capture \\
The patient's own words & Spoken & Yes & Converted into clinical language \\
Rapport and social talk & Spoken & Yes & Kept out of the note \\
\bottomrule
\end{tabularx}
\end{table}

The note needed the drug, the dose and the schedule for every previous medication, and patients could rarely give them. P9 called previous medications the one section the system could not reliably capture, because patients name them in brand names and fragments. P15 said that not a single patient could tell them what they were taking, and had stopped asking about previous medications altogether, leaving them to be written down and entered by someone else. In cardiology, notes often carried long medication lists that nobody had spoken during the consultation. The note needed them in a form that could be entered and ordered. The same held for investigations. P12 described an abdominal ultrasound order coming back as a neighbouring one, where the loss of a word made it a different test. P1 tells a patient that a cervical spine MRI is being ordered, but does not say, to the patient or anyone in the room, that the request is for dynamic views in flexion and extension, and dictates that separately. The specification the order needed had no place in the conversation the scribe was listening to.

\subsubsection{Readers of the note}
\label{sec:5.1.b}
 The note also had to serve different readers. P11 said the clinical summary passes from one health worker to the next, so that whoever sees the patient afterwards can continue the patient's care: \textit{``The goal is not to impress the patient.''} Some patients do read the note, P11 said, so P11 wanted two streams, one carrying the essence for the next clinician and one written for the patient. P7 described how the same prescription served physicians and patients. The examination findings are a communication between physicians, because another physician can relate to what was found, and they matter little to the patient. The treatment is the part that matters to the patient, and if the patient does not understand it there is room for error. Both sit in the same prescription, so it has to work for both. P6 considered their own use at the next visit and said that too much information in a note makes it harder to retrieve what is needed later. The note also had to stand as a medico-legal document. P10 called the system a good translator, and said they would not use its output in a medico-legal document about a surgical decision.

\subsubsection{Conversational content excluded from the note}
\label{sec:5.2.b}
 Physicians described excluding some conversational content from the note. P6 asked a patient who had come off a motorcycle whether they had sold the bike. P6 described this as chit-chat intended to make the patient comfortable, and did not want it in the history. Other remarks could sound equally conversational and still belong in the note. P6 recorded whether a patient was travelling abroad in two weeks, was pregnant, or was breastfeeding, and said these details mattered even though they sounded like chatter. As a shoulder surgeon, P6 also listened for whether a cricketer bowled or batted and which hand they used, because it changed the injury and the rehabilitation, while another physician would not ask. \textit{``It's not easily compartmentalised,''} P6 said. \textit{``You can't put everything in a matrix.''} Some of the consultation served the patient relationship. P10 said that half the conversation concerns a patient's children, their family, their job and whether they are under stress, and that this is completely not medically relevant. Its purpose is to show the patient that the physician is involved in their life, beyond treating a complaint and sending them home. P10 records none of it. The patient's account could also carry more than the note required. P4 described a patient explaining chest pain through a journey between two places, naming where they had gone and where the pain began. The note needed only that the pain followed exertion, whether from walking, cycling, climbing stairs or routine work at home. The account had to be reduced before it could be recorded.

\subsubsection{Code-mixed speech and clinical meaning}
\label{sec:5.3}
 Language and context affected what physicians could understand, how they translated patients' descriptions into clinical terms, and whether the generated text could be used as a clinical document. P3 spoke Bengali and Telugu and found the system more accurate with Bengali. P9 could not converse in Bengali and could follow those consultations only in part. The generated text gave P9 a record of what the patient had said, and P9 began using the system for Bengali consultations on that basis. Patients and physicians could share a language and still not speak it the same way. P9 described patients arriving from Nepal and Bangladesh who tried to converse in Hindi but spoke in single words, not sentences. P9 had to reconstruct what they meant. P9 also spoke a more formal Marathi than the rural Marathi some patients used. P9 could follow their speech but expected the system to have more difficulty capturing it.

 Physicians described converting what patients said into the terms the note uses. P12 described this as something learned in training. A patient reporting pain on going to the bathroom three times a morning gives what P12 called a rambling story, which P12 records as intermittent episodes. That clinical description is not the patient's own wording, and producing it is part of the physician's work. A patient who says they have sugar should have diabetes recorded in the note, but P5 sometimes saw notes come back saying the patient has sugar and the patient has pressure, which P5 said was not medical language. The problem was harder when the physician had to establish what a word referred to. P7's patients present with \textit{kamar dard} in Hindi, a term covering both the low back and the waist. The note recorded pain in the waist, while P7 needed to know whether the problem was spinal or abdominal. P7 also described radiating pain as \textit{jinjinar} or \textit{junjuni}, words P7 called non-standard and doubted the system would recognise. P9 said Telugu was captured most of the time, and noticed the exception once or twice. Counselling a patient about diet, P9 found that groundnuts are \textit{palli} in the Telugu they use, something else in Andhra and something else again in Rayalaseema, and had to ask the patient which they meant. Some patients gave time the same way, dating the onset of symptoms to a festival or an operation instead of a number of days, so that the physician had to work the date out with them. P15 said the system would faithfully record that something began around Sankranti, when what the note needed was an interval.

In some consultations, the generated text changed the clinical meaning of what had been said. P9 said the system performed well in English and misinterpreted in other languages. P9 described a Hindi consultation in which a patient said they had started developing hypertension since their mother's death. The generated note said that the patient's mother had died because of hypertension. The words had been captured. The Hindi construction can be read either way, as a starting point in time or as a cause. The note took the causal reading and turned the statement into a family history of hypertension that the patient had never given. A note could also carry what the physician had said back as the patient's own. P4 asked about associated symptoms to distinguish angina from conditions that mimic it, so the questions named symptoms the patient had not reported, and the generated note represented those symptoms as the patient's own. Other statements could not be traced to the consultation at all. A patient trying to describe a gallbladder problem became a note recording pain whenever the patient's girlfriend was near, and P12 said, \textit{``I don't know where it got that.''} Such a statement stayed in the record unless the physician caught it. P10 described a further case of misattribution. P10 counsels patients that surgery carries less risk than staying on medication. When a patient prefers medication, P10 explains the risk and the patient may choose medication anyway. The generated note could record P10 as having advised that medication was acceptable. \textit{``We never tell it's okay,''} P10 said. The note needed to show that P10 had explained the risks and that the patient had chosen otherwise, and P10 said the system could not translate that. The text could be clinically understandable and unsuitable as a document at the same time. P13 described the generated text as colloquial and wanted the letter to read as a professional one. Even with a separate microphone, P13 said the system was converting their language into its own. P13 stopped using it and returned to templates and typing. P4 made a similar complaint, saying that the system wrote in its own language and that this was not appropriate.

\textit{The note drew on the examination, on assistants and residents, on records that patients carried, and on previous notes, much of which never entered the conversation. The conversation, in turn, carried relational talk that the note excluded and speech in several languages whose clinical meaning the generated note could change even when every word was transcribed.}

\subsection{Reconfiguring documentation around the scribe}
\label{sec:5.4}
 Physicians changed how they worked to accommodate the system. The inventory records 55 such changes across all fifteen physicians we interviewed (Table~\ref{tab:adaptations}).

\begin{table}[!htbp]
\centering
\small
\caption{Changes physicians made in response to the system, from the adaptation inventory (Section~\ref{sec:4.5} and Appendix~\ref{app:inventory}). A physician can appear in more than one row.}
\label{tab:adaptations}
\begin{tabularx}{\linewidth}{@{}L{0.95}L{0.8}rrL{1.25}@{}}
\toprule
\textbf{Kind of change} & \textbf{Inventory category} & \textbf{Changes} & \textbf{Physicians} & \textbf{Example} \\
\midrule
Shaping what the system captured & Capture timing & 4 & 4 & Recording started after introductions and stopped after the history (P11, P12) \\
 & Input shaping & 10 & 6 & Section names announced aloud between segments of speech (P12) \\
 & Input augmentation & 7 & 4 & Examination findings spoken aloud during the examination (P7) \\
Selecting where the system was used & Scope selection & 12 & 9 & Used for follow-up patients, with first-time patients typed (P15) \\
Relocating documentation outside the system & Workflow substitution & 19 & 11 & Diagnosis typed instead of spoken (P4) \\
Other & & 3 & 3 & A separate microphone requested (P13) \\
\midrule
Total & & 55 & 15 & \\
\bottomrule
\end{tabularx}
\end{table}

\subsubsection{Shaping what the system captured}
\label{sec:5.4.a}
\label{sec:5.4.b}
\label{sec:5.4.c}
 Twenty-one of the 55 changes concerned what the system captured. Physicians controlled when the system started and stopped, and they differed on where to put those boundaries. P12 switched on after introducing themselves, because they wanted the history recorded, not the exchange of names. P11 started after the greetings and turned it off once history-taking was done, then read the transcription to see what had come through. P2 stopped at the same point. Others kept it running throughout. P8 opened the session as the patient arrived and closed it as they left, then corrected the generated note before handing over the printout.

Physicians changed how they spoke to shape the generated note. The inventory records ten such changes across six physicians. P3 asked questions about each symptom together because returning to it later put the answers in separate places in the note. P12 split their speech into segments and announced the section they were moving into because continuous speech did not produce reliable boundaries. P12 also summarised a history back to the patient so that the system would capture the summary in place of the full account. P12 dictated the plan of care separately from the recorded history, because the history came through well and the plan did not. P4 dictated in algorithms where a patient's history ran long. P6 gave up ambient conversation for dictation after the generated note came back as a wall of text. P6 also kept rapport talk out of the recording. P15 dictated the whole encounter aloud in front of the patient because conversational capture was unreliable.

In seven changes across four physicians, the physician said something aloud purely so that the system would capture it. P7 spoke examination findings aloud while examining the patient, because the findings would otherwise not enter the recording. P11 announced each prescription so that the drugs would be captured, after finding that they otherwise reached no section of the note. P9 asked more leading questions so that answers would be captured, and used the microphone for values and previous medications when brand names and numbers were not coming through. P15 found the examination section wrong and recorded again into that section instead of retyping it. P11 stopped announcing prescriptions once a patient was on about ten drugs, because saying each one aloud was no longer practical.

\subsubsection{Selecting where the system was used}
\label{sec:5.4.d}
 Nine physicians narrowed or extended where they used the system, across twelve recorded behaviours. P4 kept it for routine cases with a typical pattern, P5 stopped using it for long or multi-symptom histories, and P15 used it for follow-ups while typing first-time cases. P12 avoided it with patients who could not understand what it was doing, which they described as a question of fairness, not accuracy. P9 expanded use instead. They began with English consultations, extended use to Bengali because the generated text gave them a history they could not otherwise follow, and eventually used it for most consultations while limiting it to the history. P6 turned off most sections as irrelevant to orthopaedics. P10 typed most notes and used the system rarely, and P11 stopped after ten or twenty patients and went back to typing.

\subsubsection{Relocating documentation outside the system}
\label{sec:5.4.e}

The largest group, nineteen changes across eleven physicians, moved documentation out of the system. Some substitutions were targeted. P1 used a dictaphone for surgical detail, which did not reach the ambient recording. P4 typed the diagnosis, P2 typed examination findings, and P14 wrote surgical details separately because most surgery types were not in the system. Others replaced the system more broadly. P5, P6, P11 and P15 moved to templates. P8 gave the patient a printout before they left and updated the record afterwards, and wrote on paper when the network failed. P14's department went back to paper for most notes after repeated printing failures and glitches that nobody was addressing. Seven physicians had stopped using the system by the time of interview (Table~\ref{tab:participants}). The reasons they gave included correction taking longer than typing, symptoms and history that were missed or came back altered, and the generated note taking longer to produce than working in the record directly.

Physicians often continued to use the system for some sections of the note while producing other sections by typing, templates, paper or dictation. In nearly all substitutions that named a section, it was the examination, a coded entry such as the diagnosis, an investigation, a medication or a surgical procedure, or content carried forward from an earlier visit. The history usually remained with the system. Physicians gave three kinds of reason. First, some material was never spoken. P2 typed examination findings because the examination was not narrated, and P1 typed investigation specifications that were never said to the patient. Second, some material had to match the hospital's master lists. P4 typed the diagnosis because the generated terminology was imprecise, and P14 wrote surgical details separately because most surgery types were not in the system. Third, some material did not change between visits. P11 carried the past history forward because it was stable, and P13 copied the previous note for review patients. These were the same sections that other physicians spoke aloud for the system (Section~\ref{sec:5.4.a}).

The inventory records three other changes, each made by one physician. P13 asked for and was given a separate microphone. P15 stopped reconciling previous medications while the recording was running because it took too long. P7 left small errors uncorrected, with about five minutes a patient for correction and no more.

\textit{Physicians reorganised their documentation around the system by changing what it captured, where they used it, and which sections of the note they produced with it. Most kept the system for the history and moved the examination, coded entries and content from earlier visits elsewhere, by speaking them aloud or producing them another way.}

\section{Discussion}
\label{sec:6}

The physicians we interviewed produced their notes from more than the conversation the scribe recorded. A note drew on the examination, on histories taken by assistants and residents, on printed reports and handwritten documents that patients brought with them, and on the record of the previous visit (Section~\ref{sec:F2}). The scribe automated the spoken part of this process. The rest of the documentation work remained, and it changed where it was done and who did it (Sections~\ref{sec:F1} and~\ref{sec:5.4}).

Earlier studies of ambient scribes have seen less of this process, for two reasons. The first is methodological. Most evaluated the generated note against the recorded consultation~\cite{anderson2025,ha2025,reddy2026,rabotin2026,sahl2026}, or measured documentation time and clinicians' satisfaction~\cite{rotenstein2026,lukac2025,tan2026,shah2025a,duggan2025}. Interview studies asked clinicians mainly about the system and their edits to its drafts~\cite{vantiem2026,guo2026b,shankar2026}. Our interviews instead examined how each physician had documented before the system was introduced, and how that practice changed once the system was in use.

The second reason concerns the settings studied. Most earlier studies took place in outpatient clinics in the United States and Europe, where clinicians write their own notes in an established electronic record and consult in one working language~\cite{vanlinschoten2026,rotenstein2026}. In the hospitals we studied, physicians saw twenty to seventy patients a day, most outpatient consultations were documented by hand, part of each history was taken by assistants and residents, and notes were written in English from code-mixed speech (Sections~\ref{sec:3.1}, \ref{sec:3.2} and~\ref{sec:5.1.a}). The deployment therefore tested ambient scribing where its central assumption, that a note can be produced from one recorded conversation, holds least, and the scribe worked as the contrast agent described in the introduction.

\subsection{\texorpdfstring{The documentation process as the unit of analysis}{The documentation process as the unit of analysis}}
\label{sec:6.1}

Research on ambient documentation should take the documentation process as its unit of analysis, with the generated note as one part of it.

A similar point was made when electronic records were introduced. Clinicians adapted their work to what the record could and could not hold, kept paper and informal notes alongside it, and developed workarounds that later studies treated as part of the design of the system in use~\cite{park2012,park2012ijmi,park2013,flanagan2013}. An ambient scribe raises the same question at a different point. The electronic record changed where the note was written and asked the clinician to supply its structure. The scribe changes where the note's content comes from. It takes the conversation and returns prose, which the physician then has to fit to the structure of the record (Section~\ref{sec:5.5}).

This has a consequence for evaluation. Evaluations that score a generated note against the recording or a transcript treat an omission as information that was said and did not reach the note~\cite{anderson2025}. The material our physicians supplied from elsewhere is not an omission in this sense, and no comparison of a draft with a final note, or of a generated note with a physician's own, can detect it. Evaluating ambient documentation therefore requires three further questions. The first is whether the information the note needed entered the system at all (Section~\ref{sec:F2}). The second is whether the generated text became an entry the record could accept (Section~\ref{sec:5.5}). The third is whether each statement kept its source and its evidential standing (Section~\ref{sec:6.2}).

\subsection{\texorpdfstring{Redistribution of documentation work}{Redistribution of documentation work}}
\label{sec:6.2}

Research on data work in healthcare describes the effort of registering, organising and moving clinical information so that others can use it, much of which falls to roles that surround the clinician~\cite{bossen2019,moller2020}. Our findings extend this account in three ways.

First, part of the data work moved into the consultation and into speech. Physicians named the section they were moving into, asked about each symptom in one place so that the answers stayed together, and spoke examination findings and coded entries aloud for the system (Section~\ref{sec:5.4.a}). Much of this work had previously been done at the keyboard or on paper, often after the patient's account was complete (Section~\ref{sec:5.1.a}). With the scribe it was done in talk, in front of the patient. Clinicians in other settings have described narrating examinations and their reasoning so that a scribe would capture them~\cite{guo2026b,shankar2026}. In our deployment the narration also carried the structure of the note, its sections and its coded entries, because these were what the record required.

Second, the data work that followed generation fell to the physician. Before the scribe, part of each note was produced by assistants and residents, and some physicians handed documentation to an assistant once the clinic passed thirty or forty patients (Section~\ref{sec:5.1.a}). The scribe recorded the physician's consultation, so checking the generated note, converting its text into entries from the hospital's master lists, and waiting for it with the patient present fell to the physician (Section~\ref{sec:F1}). In some hospitals, clinical documentation integrity specialists review the codes an AI system suggests before they enter the record~\cite{bossen2023}. In our deployment the physician did this review. A sentence could be clinically correct and still fail to become a usable entry (Section~\ref{sec:5.5}).

Third, checking the source and standing of statements became part of the work. A question asked to distinguish angina from conditions that mimic it returned as symptoms the patient had reported. A patient's account of when hypertension began was recorded as a family history the patient had never given (Section~\ref{sec:5.3}). In each case the words were present in the conversation, and the generated note changed who was responsible for the claim or what standing it had. Clinicians elsewhere have reported statements attributed to the wrong speaker~\cite{guo2026b,ohde2026}. Our cases show that this can occur even when every word is transcribed correctly, and that writing an English note from speech in another language adds a further route, since one construction can be read as a point in time or as a cause. In social work, it has been argued that the transcript of an AI scribe, because it appears objective and complete, can carry more authority than the workers' own observations~\cite{joung2026}. A generated note that reads as a faithful record may carry similar authority, which makes a misattributed statement harder to notice.

Physicians also moved some documentation out of the system, into typing, templates, paper, dictation and assistants (Section~\ref{sec:5.4.e}). Studies of data work have described people keeping information out of systems to protect those it concerns, or because records can be audited, subpoenaed or repurposed~\cite{head2026,darian2025}. Our physicians gave different reasons, which concerned whether the material was spoken, whether it had to match the hospital's master lists, and whether it changed between visits. The history, which was spoken, usually stayed with the system.

\subsection{\texorpdfstring{Relation to studies of ambient scribing in other settings}{Relation to studies of ambient scribing in other settings}}
\label{sec:6.3}

Table~\ref{tab:comparison} places our findings alongside studies of ambient scribes in other settings. Findings shared with those studies are likely to arise from ambient scribing itself, independent of this system or setting. Others were reported elsewhere but had larger consequences here, because in our setting more of the note came from sources other than the conversation. A few have not been reported in the peer-reviewed studies of ambient scribes that we reviewed.

For example, examination findings also went unspoken in Dutch general practice~\cite{vanlinschoten2026}, but at our patient volumes physicians had little time to narrate an examination, so more of it stayed outside the recording. With parts of the history taken by assistants and residents before the physician began, more of the note came from people the scribe did not hear (Section~\ref{sec:5.1.a}).

Time is the clearest case of a larger difference. Studies in the United States measure savings in time spent in the record, including time after clinic hours~\cite{rotenstein2026,lukac2025}. No physician in our study described completing notes after clinic hours. They documented during or soon after each consultation, on paper, or through an assistant, and several had already reduced a note to a few minutes of typing (Section~\ref{sec:5.1.c}). The scribe added time for those physicians and saved time for a physician who wrote notes by hand. In hospitals where much of the documentation is still handwritten, as in ours (Section~\ref{sec:3.2}), a scribe may offer a quicker route to a digital note. Its value then depends on the practice it replaces more than on the minutes it removes.

\begin{table}[!htbp]
\caption{Findings of this study compared with prior studies of ambient scribes in other settings. Relation: Shared (reported elsewhere and similar here), Larger here (reported elsewhere, with greater consequences in our setting), Not reported (not found in prior studies). Arises from: our system's design, ambient scribing in general, or our specific setting. Section numbers refer to this paper.}
\label{tab:comparison}
\footnotesize

\begin{tabularx}{\linewidth}{>{\raggedright\arraybackslash}X >{\raggedright\arraybackslash}p{0.15\linewidth} >{\raggedright\arraybackslash}p{0.11\linewidth} >{\raggedright\arraybackslash}p{0.17\linewidth}}
\toprule
\textbf{Finding in this study} & \textbf{Similar finding in prior work} & \textbf{Relation} & \textbf{Arises from} \\
\midrule
Physicians checked and restructured the generated draft (\ref{sec:5.6.a}) & \cite{guo2026a,vantiem2026} & Shared & Ambient scribing \\
One note served readers who needed different things (\ref{sec:5.1.b}) & \cite{vantiem2026} & Shared & Ambient scribing \\
Use was concentrated among a minority of physicians (\ref{sec:3.3}) & \cite{tierney2024,tierney2025} & Shared & Ambient scribing; Setting \\
Examination findings were not spoken and were typed or narrated (\ref{sec:5.2.a}, \ref{sec:5.4.a}) & \cite{vanlinschoten2026,guo2026b} & Larger here & Ambient scribing \\
Physicians spoke for the system, naming sections and timing the recording (\ref{sec:5.4.a}) & \cite{guo2026b,shankar2026} & Larger here & Ambient scribing \\
Statements were attributed to the wrong speaker (\ref{sec:5.3}) & \cite{guo2026b,ohde2026} & Shared & Ambient scribing \\
Physicians left parts of the conversation out of the note (\ref{sec:5.2.b}) & \cite{atiku2026} & Shared & Ambient scribing \\
Generated text contained statements that could not be traced to the consultation (\ref{sec:5.3}) & \cite{razaghi2026,sasseville2025} & Shared & This system; Ambient scribing \\
Part of the note was produced by assistants and residents before the physician spoke (\ref{sec:5.1.a}) & \cite{park2012ijmi,rule2025} & Larger here & Setting \\
Time saved depended on the practice the scribe replaced (\ref{sec:5.1.c}) & \cite{rotenstein2026,lukac2025} & Larger here & Setting \\
A correctly transcribed Hindi sentence carried a different clinical statement in the English note (\ref{sec:5.3}) & \cite{hu2026,fustercasanovas2026} & Larger here & Ambient scribing; Setting \\
Converting generated text into coded entries fell to the physician (\ref{sec:5.5}) & \cite{bossen2023} & Larger here & This system; Setting \\
Waiting for generation with the patient present (\ref{sec:5.6.b}) & -- & Not reported & This system \\
Printing and saving failures disrupted use (\ref{sec:5.1.c}, \ref{sec:5.4.e}) & -- & Not reported & This system \\
The transcript helped a physician who did not share the patient's language (\ref{sec:5.3}) & -- & Not reported & Setting \\
\bottomrule
\end{tabularx}
\end{table}

The setting is multilingual, as are many settings studied elsewhere, including interpreter-mediated English--Spanish consultations~\cite{rodriguez2026,rabotin2026}, reenacted code-mixed consultations~\cite{hu2026} and an Arabic-to-English scribe~\cite{sahl2026}. In our consultations, which took place in actual care, the same speakers moved between languages within a sentence without an interpreter, and the physician wrote the note in English. The difference that mattered was that the note was written in English from speech in other languages, often code-mixed, and this could change what a correctly transcribed sentence meant. The physician also had to establish what a word referred to and turn an onset dated by a festival into an interval of days (Section~\ref{sec:5.3}).

\subsection{\texorpdfstring{Generalisability beyond this system and setting}{Generalisability beyond this system and setting}}
\label{sec:6.4}

The changes physicians made show which assumptions of the system did not hold. Changes to what the system captured show that it treated the whole recorded encounter as material for the note, and continuous speech as carrying the note's structure (Section~\ref{sec:5.4.a}). Changes to where it was used show that it treated consultations as alike (Section~\ref{sec:5.4.d}). Changes that moved documentation out of it show that it assumed a single path into the record (Section~\ref{sec:5.4.e}).

Table~\ref{tab:comparison} marks which of our findings belong to this system and which to ambient scribing in general. Generation after the recording stopped, output in continuous prose, and the mapping of text to the hospital's master lists belong to this system, and a different design could change them. So do the time taken to generate a note, the printing and saving failures, and errors that come from this system's speech recognition and language model, such as misheard terms, statements that cannot be traced to the consultation, and text in the system's own register. Information that was never spoken, the decision about which parts of the conversation belong in the note, the attribution of statements, a note that serves several readers, and a note produced by several people belong to any scribe that works from the recording of a consultation. These arise even when every word is recognised correctly, so a better recognition engine would not remove them. Nor would it remove the Hindi case in Section~\ref{sec:5.3}, which differs from the transcription and meaning errors reported elsewhere~\cite{hu2026,fustercasanovas2026}. Whether these findings hold elsewhere is likely to depend on several conditions, chief among them who writes the note, whether its parts can be completed separately, what practice the scribe replaces, and how many people speak in the consultation.

Rural clinics, primary care and emergency departments differ on each of these conditions. In rural clinics, regional forms of a language, background noise and several family members speaking at once would make more of the conversation difficult to transcribe and attribute. Infrastructure would also matter more. A scribe that depends on network connectivity, a reliable power supply and working printers is harder to sustain where these are intermittent, and network instability has been named as a barrier to scaling scribes~\cite{ohde2026}. Even in our hospitals, one physician wrote on paper whenever the network failed, and one department returned to handwritten notes after repeated printing failures (Section~\ref{sec:5.4.e}). In primary care, one clinician often writes the note from one conversation, which is closer to the settings where scribes have been evaluated, although high patient volume would again leave little time for narration. In emergency care, documentation competes with treatment, and in trauma resuscitation checklist prompts went unanswered while team leaders attended to the patient~\cite{mastrianni2021}, leaving little opportunity to check what a scribe produces.

We therefore expect the findings about unspoken information and attribution to hold across these settings. The findings about assistants, the hospital's master lists and the records patients carry depend on how each setting organises documentation, and some of them may be specific to urban tertiary hospitals. The conditions we describe do not hold in every hospital in the Global South, and parts of them occur in the Global North. The findings therefore apply to settings that share them.

\subsection{\texorpdfstring{Implications for design}{Implications for design}}
\label{sec:6.5}

Table~\ref{tab:design} summarises five directions for design, which we develop below.

\begin{table}[!htbp]
\caption{Directions for the design of ambient documentation systems. Each row gives what we observed, what a system could do in response, and where the direction applies.}
\label{tab:design}
\footnotesize
\begin{tabularx}{\linewidth}{@{}L{0.72}L{1.3}L{1.3}L{0.68}@{}}
\toprule
\textbf{Direction} & \textbf{What we observed} & \textbf{What a system could do} & \textbf{Applies to} \\
\midrule
D1. Sources beyond the conversation & Examinations done in silence, medicine names read from strips, and assistants and printed reports supplying the note (\ref{sec:F2}) & Take in images of medicine strips, prescriptions from other hospitals and printed reports; offer an examination form for findings that differ from normal, while the physician decides what enters the note & Most relevant where documentation is shared and partly on paper \\
\addlinespace
D2. Provenance of statements & Statements changed their source or standing on the way into the note, and correct text still had to be matched to the hospital's master lists (\ref{sec:5.5}, \ref{sec:5.3}) & Show where each statement came from, what the system inferred, and how text was mapped to a structured entry, including what a word refers to and how time is expressed in code-mixed speech & Any ambient scribe \\
\addlinespace
D3. Outputs for different readers & The next clinician, the patient, the physician at the following visit and searches across patients each needed something different (\ref{sec:5.1.b}) & Produce more than one form of the note from the same recording & Any ambient scribe \\
\addlinespace
D4. Differences between physicians & Physicians differed in the sections they used, what they carried forward, how much they wrote and how they divided work with an assistant (\ref{sec:5.1.a}, \ref{sec:5.4}) & Let physicians choose which parts of the note the system produces, and account for parts completed before the consultation & Most relevant where documentation is shared \\
\addlinespace
D5. The work the system adds & Generation after the recording stopped held the physician while the patient was still present (\ref{sec:F1}) & Generate the note during the encounter, or let the physician move on and return to the note later, and count the work the system adds in evaluations & Any ambient scribe; most pressing at high volume \\
\bottomrule
\end{tabularx}
\end{table}

\textbf{D1. Sources beyond the conversation.} Documentation systems should take in information from sources other than the conversation, while leaving the physician to decide what enters the note. An image of a medicine strip, a prescription from another hospital or a printed report could supply information the microphone could not, and an examination form could let the physician record only the findings that differed from normal. More sources also enlarge the problem of selection, and the deployment shows that the content of a source cannot by itself settle what belongs in the note.

\textbf{D2. Provenance of statements.} Systems should keep visible where each statement came from and how it was transformed. Statements can change their source or standing between the consultation and the note (Section~\ref{sec:6.2}). Information captured correctly may still have to be matched against the hospital's formulary or code list before it becomes an entry (Section~\ref{sec:5.5}). A design that shows the source of each statement, what the system inferred, and how it mapped the text to a structured entry would let physicians check these steps directly. For code-mixed speech, the design would also need to handle what a word refers to and how time is expressed.

\textbf{D3. Outputs for different readers.} A note may need more than one form. The next clinician wants the essence of the visit, the patient wants instructions they can follow, the physician at the following visit wants what has changed, and searching across patients needs structured entries (Section~\ref{sec:5.1.b}). Writing by hand limits a physician to one document for all of these readers, and generation from a recording does not share that limit.

\textbf{D4. Differences between physicians.} Systems need to accommodate differences in how physicians organise documentation. Physicians differed in which sections were relevant, what they carried forward from the last visit, how much they wrote, and how they divided the work with an assistant (Sections~\ref{sec:5.1.a} and~\ref{sec:5.4}). A system should let physicians choose which parts of the note it produces, and should take account of the parts that someone else completes before the consultation begins.

\textbf{D5. The work the system adds.} Designs and evaluations should count the work that a scribe adds. Our system produced the note after the recording stopped, so processing could hold up the physician while the patient was still present (Section~\ref{sec:5.6.b}). In a high-volume clinic, that delay becomes part of the work of seeing patients. A system could generate the note during the encounter, or let the physician move on and return to the note later.

\section{Limitations and scope}
\label{sec:7}

This study describes one ambient scribe deployed in the outpatient departments of two tertiary hospitals, which also train residents, in one hospital system in urban India. Section~\ref{sec:6.4} discusses which findings are likely to depend on this system and setting. Separating the two fully would require a comparison with an independently developed system, or with another site using the same system. The comparison with other settings in Table~\ref{tab:comparison} rests on published studies, most of which evaluated the generated note or documentation time, so a finding marked as not reported may not have been examined. Our qualitative evidence comes from fifteen physicians who had used the system and knew that the research team had built it, which may have shaped what they chose to report. Their accounts of how they documented before the deployment were given afterwards and are retrospective. Observations by the implementation team informed the interview guide and helped us check physicians' accounts of how the system behaved, but they were not recorded as field notes or analysed as data. The adaptation inventory records the range of changes physicians described, but does not establish how often those changes occurred or why other physicians with access used the system little or not at all. We did not interview patients or assess effects on patient care.

\section{Conclusion}
\label{sec:8}

Ambient scribing became one way information entered the note, alongside examinations, prior notes, medicines, assistants and the other documentary practices already in place. Some of what physicians needed never reached the recording, and some of what the recording captured was deliberately left out. Physicians changed how they used the system around those differences, sometimes changing what they said so that it could be captured and sometimes using another way of entering it. The system was also useful in ways physicians had not expected. Ambient capture gave one physician a record of consultations held in a language the physician could follow only in part. For others, examination findings, medications, diagnoses or plans still had to enter through another path. None of them ended up with a generated note and a few edits. Documentation work continued around it, in reading drafts, in waiting for them, in speaking findings aloud, in checking structured entries and in deciding what should stay outside the note. Through all of it the physicians kept the decisions about what the note would say. In this sense the scribe acted as a contrast agent for the documentation process around it. Evaluating ambient documentation therefore means looking past the draft itself, to the other routes by which information reaches the note and the work that connects them. Where, as in the hospitals we studied, ambient scribes are introduced while electronic records are still being taken up, unevenly across departments and physicians, speech may become a main route into the record, and the design of these systems may shape what the record contains. The practices forming around them deserve study while they are still taking shape.

\begin{acks}
We thank the fifteen physicians who took part in the interviews and agreed to be acknowledged: Dr.~Anne Uday Kiran, Dr.~Goutam Bachu, Dr.~Rajkoti Reddy~G., Dr.~Abhirama Chandra Gabbita, Dr.~Harshad Jawalkar, Dr.~Suresh Kanasani, Dr.~Mahender Kumar Medisetty, Dr.~Chandan S.~Metage, Dr.~P.~Ashwani, Dr.~Kiran Kumar Pasam, Dr.~Nilkanth C.~Patil, Dr.~Chandramukhi Dhiraj Sunehra, Dr.~Srinivas Thati, Dr.~Sai Tarun~V. and Dr.~Kalyan Kumar Varma. We also thank the outpatient staff and physician assistants of both hospitals who supported the deployment.
\end{acks}

\section*{Author contributions}
Naren Akash conceived and designed the study, developed the software, conducted the interviews, reviewed the transcripts, carried out the thematic analysis and the first pass of the adaptation inventory, administered the project and wrote the original draft. Ratna Kumar Natta provided clinical input on the deployment and on the interpretation of the findings. Shriti Raj contributed to the methodology and reviewed and edited the manuscript. Mohit Jain advised on the positioning of the contribution and the structure of the paper, and reviewed and edited the manuscript. Gaurav Mojasia managed the engineering of the system and its deployment into hospital operations. Kinjal Saxena supervised the technical work and the deployment, and provided resources. Gnapika Chowdary, Krutali Khokhar and Prateek Pareek formed the implementation team and supported the deployment in day-to-day operations. Juhi Rais carried out the regulatory and data-governance review. Rakesh Kalapala provided clinical oversight and resources. D.~Nageshwar Reddy supervised the work and provided resources. All authors approved the final manuscript.

\section*{Funding}
This work was carried out within AIG Hospitals and received no external funding.

\section*{Competing interests}
Ten of the authors are employed by AIG Hospitals, where the system was developed and deployed. The other authors declare no competing interests.

\section*{Data availability}
The consultation recordings, transcripts and interview recordings contain identifiable patient and physician information and are not shared. The coding frame (excluding three codes concerning individual comparisons), the interview guide and the full adaptation inventory are provided in the appendices.

\bibliographystyle{plainnat}
\bibliography{refs}

\clearpage
\appendix
\section{Adaptation inventory}
\label{app:inventory}

The inventory described in Section~\ref{sec:4.5} was constructed separately from the thematic analysis in Section~\ref{sec:4.4} to identify system-linked behavioural changes.

One author read the corpus and extracted candidate behaviours, recording the turn at which each was described. A second author, who could see the first pass, then worked through each candidate in the transcripts, confirming or rejecting it, adding cases the first pass had missed, and running a set of counterexample searches. Candidate behaviours were classified as system-linked only where the transcript gave a basis for linking the change to the system. Candidates for which linkage remained unclear, and those where the transcript indicated that the practice predated the system or was independent of it, were retained in the table for the audit trail but excluded from that group.

\subsection{Distribution of classified behaviours}

Each behaviour is counted once under its primary category. Twenty-two rows carry a secondary category, shown in the inventory below. Where they do, the participant is counted under that category in the last column. Secondary assignments overlap, so the last column does not total.

\begin{table}[h!]
\centering
\small
\caption{Classified behaviours by category and by participant. Each behaviour is counted once under its primary category.}
\label{tab:categories}
\begin{tabularx}{\linewidth}{@{}Xrrr@{}}
\toprule
\textbf{Category} & \textbf{Behaviours} & \textbf{Physicians, primary} & \textbf{Physicians, with secondary} \\
\midrule
Workflow substitution & 19 & 11 & 15 \\
Scope selection & 12 & 9 & 12 \\
Input shaping & 10 & 6 & 7 \\
Input augmentation & 7 & 4 & 5 \\
Capture timing & 4 & 4 & 4 \\
Other & 3 & 3 & 3 \\
\midrule
\textbf{Total} & \textbf{55} & \textbf{15} & \\
\bottomrule
\end{tabularx}

\vspace{14pt}
\begin{tabular*}{\linewidth}{@{\extracolsep{\fill}}lrrrrrrrrrrrrrrr@{}}
\toprule
& \textbf{P1} & \textbf{P2} & \textbf{P3} & \textbf{P4} & \textbf{P5} & \textbf{P6} & \textbf{P7} & \textbf{P8} & \textbf{P9} & \textbf{P10} & \textbf{P11} & \textbf{P12} & \textbf{P13} & \textbf{P14} & \textbf{P15} \\
\midrule
Behaviours & 3 & 3 & 2 & 4 & 3 & 4 & 3 & 4 & 5 & 2 & 6 & 6 & 3 & 2 & 5 \\
\bottomrule
\end{tabular*}
\end{table}

\clearpage
\subsection{Full inventory}

The complete table follows, ordered by identifier.

\footnotesize
\rowcolors{2}{gray!7}{white}
\begin{xltabular}{\lpwidewidth}{@{}p{0.45in}p{0.5in}L{1.5}L{0.95}L{0.8}L{0.75}@{}}
\caption{Adaptation inventory. All 66 candidate behaviours with the stated reason, the category assigned, and the part of the note each concerned. Rows marked $\dagger$ were not classified as system-linked: seven were left unclear and four were judged not linked to the system. Transcript turn references are held with the study data.}\label{tab:inventory}\\
\toprule
\textbf{ID} & \textbf{Participant} & \textbf{Behaviour as described} & \textbf{Stated reason} & \textbf{Category} & \textbf{Part of the note named} \\
\midrule
\endfirsthead
\toprule
\textbf{ID} & \textbf{Participant} & \textbf{Behaviour as described} & \textbf{Stated reason} & \textbf{Category} & \textbf{Part of the note named} \\
\midrule
\endhead
\midrule
\multicolumn{6}{r@{}}{\footnotesize\emph{continued on next page}}\\
\endfoot
\bottomrule
\endlastfoot
\endfoot
\bottomrule
\endlastfoot
AD001 & P1 & Dictaphone used after the examination in place of ambient capture & Ambient missed clinical terms & Workflow substitution (also Input shaping) & post-examination note \\
AD002 & P1 & Investigation specifications typed manually & Never verbalised to the patient & Workflow substitution & investigation specifications \\
AD003 & P2 & Recording stopped once history-taking ended & Stopped checking output & Capture timing & history \\
AD004 & P2 & Examination findings typed & Examination not verbalised & Workflow substitution & examination \\
AD005 & P2 & Discontinued use & History captured differently from what was said & Workflow substitution & \\
AD006 & P3 & All questions about one symptom asked contiguously & Returning to a symptom logged it separately & Input shaping & symptom history \\
AD007 & P3 & Discontinued use & Correction exceeded typing time & Workflow substitution & \\
AD008 & P4 & Diagnosis typed rather than spoken & Diagnosis terminology imprecise & Workflow substitution & diagnosis \\
AD009 & P4 & Dictated in algorithms rather than letting narrative stand & Patient histories over-elaborated & Input shaping & history \\
AD010 & P4 & Used the sections taking directed speech & Those sections had fewer errors & Input shaping (also Scope selection) & note sections \\
AD011 & P4 & Restricted to routine, typical-pattern cases & Complex cases needed long correction & Scope selection & consultation/case type \\
AD012 & P5 & Reverted to saved preferences and templates & Two or three clicks, faster & Workflow substitution & presenting complaint / note templates \\
AD013 & P5 & Stopped using it for long or multi-symptom histories & Failed beyond 10-15 minutes of history & Scope selection (also Workflow substitution) & history \\
AD014 & P5 & Abandoned after trying it on every patient & False information required full re-checking & Workflow substitution & \\
AD015 & P6 & Most note sections turned off & Generic sections irrelevant to orthopaedics & Scope selection & note sections \\
AD016 & P6 & Switched from ambient conversation to dictating & Ambient produced a wall of text & Input shaping & speech/input mode \\
AD017 & P6 & Moved to templates and free typing & Output still modified by the system & Workflow substitution & note \\
AD018 & P6 & Rapport talk withheld from the record & Chitchat has clinical purpose, no documentary status & Input shaping & rapport/chitchat \\
AD019 & P7 & Examination vocalised aloud while performing it & Examination otherwise not captured & Input augmentation & examination \\
AD020 & P7 & Usage reduced; moved towards typing & Fabricated content, missing capture & Scope selection (also Workflow substitution) & general system use \\
AD021 & P7 & Small errors left uncorrected & Correction rationed at ~5 min per patient & Other & generated note / verification \\
AD022$^{\dagger}$ & P7 & Used only in the room where it is installed & Two rooms, one equipped & Scope selection & room / environment \\
AD023 & P8 & Session opened as the patient arrived, closed as they left & Bounding capture to the encounter & Capture timing & encounter \\
AD024 & P8 & Written on paper when network or application failed & Infrastructure & Workflow substitution & note/document \\
AD025 & P8 & Abandoned; returned to typing & Symptoms not captured; re-typing required & Workflow substitution (also Scope selection) & general note workflow \\
AD026 & P9 & Expanded from English-only to Bengali to most consultations & Compensated for his own limited Bengali & Scope selection & language / consultation scope \\
AD027 & P9 & More leading questions so answers would be captured & Free narrative not captured well & Input augmentation & history / surgical history \\
AD028 & P9 & Microphone used for values and previous medications & Brand names and numbers not captured & Input augmentation (also Scope selection) & values; previous medications \\
AD029 & P9 & Restricted to the history portion & Other sections need typed entry & Scope selection (also Workflow substitution) & history \\
AD030 & P9 & Not used for pre-worked-up patients & No narrative to capture & Scope selection & history / consultation type \\
AD031 & P10 & Most notes typed; system used rarely & Not adequate for medico-legal documents & Scope selection (also Workflow substitution) & note / medico-legal document \\
AD032 & P10 & Non-medical relational talk excluded from the record & Family and life questions not documentation & Input shaping & rapport/chitchat \\
AD033 & P11 & Each prescription announced aloud & Prescriptions otherwise missed & Input augmentation & prescriptions \\
AD034 & P11 & Announcement abandoned when there were many drugs & Not feasible at ~10 drugs & Input augmentation (also Scope selection) & prescriptions \\
AD035 & P11 & Recording started after greetings, stopped after the history & Bounding capture to the history & Capture timing & history \\
AD036 & P11 & Stopped after roughly 10-20 patients; reverted to typing & Transcription quality & Scope selection (also Workflow substitution) & general system use \\
AD037 & P11 & Templates and copy-forward used instead & Past history stable across visits & Workflow substitution & past history / medications \\
AD038 & P12 & Speech split into segments; section headings announced & Boundaries not detected in continuous speech & Input shaping (also Input augmentation) & note sections / headings \\
AD039 & P12 & Recording started only after introductions & Wants history recorded, not the greeting & Capture timing & history / introduction \\
AD040 & P12 & Avoided use with patients who could not understand it & Ethical - not fair to record somebody & Scope selection & patient eligibility / encounter \\
AD041 & P12 & Summarised back to the patient so the summary was captured & Patient narrative unstructured & Input shaping (also Input augmentation) & history / summary \\
AD042 & P12 & Used in morning OPD but not near the operating theatre & No system there; time pressure & Scope selection (also Workflow substitution) & location / OPD vs theatre \\
AD043 & P14 & Reverted to paper documentation & Printing failures, glitches, no coordinator & Workflow substitution & note/document \\
AD044 & P14 & Surgical details written separately & Most surgery types not in the system & Workflow substitution (also Scope selection) & surgical details \\
AD045 & P15 & Whole encounter dictated aloud in front of the patient & Conversation capture unreliable & Input shaping (also Input augmentation) & encounter / history / examination / plan \\
AD046 & P15 & Hybrid: system for follow-ups, typing for first-time cases & Delay on new complex cases & Scope selection (also Workflow substitution) & follow-ups vs first-time cases \\
AD047$^{\dagger}$ & P15 & Patient records photographed before starting & History drifts once documentation is visible & Other & patient records / pre-documentation \\
AD048 & P15 & Medication reconciliation stopped while recording & Too slow while audio recording & Other & medication reconciliation \\
AD049$^{\dagger}$ & P15 & Deferred to a physician assistant above ~30 patients & Volume & Workflow substitution & documentation labour / volume \\
AD050 & P15 & Two saved templates used instead & Faster & Workflow substitution & note templates \\
AD051 & P13 & Stopped ambient capture; moved to templates & Output colloquial, not professional & Workflow substitution & note / ambient capture \\
AD052 & P13 & Separate microphone requested and used & Attempt to improve capture quality & Other & microphone hardware \\
AD053 & P13 & Previous note copied forward for review patients & Follow-ups largely unchanged & Workflow substitution & follow-up note \\
AD054$^{\dagger}$ & P13 & Examination findings written by hand & Examination not picked up at all & Other & examination \\
AD055$^{\dagger}$ & P3 & Microphone switched on at the start of the consultation and kept on to the end & Bounding capture to the encounter & Capture timing & encounter \\
AD056$^{\dagger}$ & P7 & Microphone started as the patient enters, stopped when the consultation ends & Bounding capture to the encounter & Capture timing & encounter \\
AD057 & P11 & Drugs mentioned explicitly so they are captured & Drugs not captured in any section & Input augmentation (also Scope selection) & drugs / prescriptions \\
AD058 & P12 & Plan of care dictated separately from the recorded history & History captures well; plan of care does not & Input shaping (also Scope selection) & plan of care / history \\
AD059$^{\dagger}$ & P12 & Recording switched off during the consultation when needed & Control over capture & Capture timing & encounter \\
AD060$^{\dagger}$ & P4 & Summary written after the consultation for long or complicated cases & Reports to go through; complex presentation & Workflow substitution (also Scope selection) & post-consultation summary \\
AD061$^{\dagger}$ & P9 & Documentation begun after history-taking and examination are complete & Sequencing & Workflow substitution & documentation timing \\
AD062$^{\dagger}$ & P10 & Notes made in a block roughly ten minutes after each session & Prefers dictation; types afterwards & Workflow substitution & post-consultation note \\
AD063$^{\dagger}$ & P13 & Used across all sections, from presenting complaint to plan & & Scope selection & note sections \\
AD064 & P8 & Printout given before the patient leaves; record updated afterwards & Patient must leave with a document & Workflow substitution (also Capture timing) & note / patient departure \\
AD065 & P1 & Dictaphone used specifically for surgical detail, which the ambient recording never captured & Surgery names absent from ambient output & Workflow substitution (also Scope selection) & surgical detail \\
AD066 & P15 & Re-records into the individual section that came out wrong & Examination section wrong & Input augmentation (also Scope selection) & systemic examination \\
\end{xltabular}
\twocolumn
\section{Coding frame and transcript excerpts}
\label{app:codebook}

The coding frame used in the reflexive thematic analysis in Section~\ref{sec:4.4} is shown below, with an illustrative transcript excerpt for each code. It is separate from the adaptation inventory in Appendix~\ref{app:inventory}. Three codes concerning individual comparisons are omitted.

\onecolumn
\footnotesize
\rowcolors{2}{gray!7}{white}
\begin{xltabular}{\lpwidewidth}{@{}L{0.51} L{0.64} L{1.85}@{}}
\caption{Coding frame used in the reflexive thematic analysis, with an illustrative transcript excerpt for each code.}\label{tab:codebook}\\
\toprule
\textbf{Category} & \textbf{Code} & \textbf{Illustrative transcript excerpt} \\
\midrule
\endfirsthead
\toprule
\textbf{Category} & \textbf{Code} & \textbf{Illustrative transcript excerpt} \\
\midrule
\endhead
\midrule
\multicolumn{3}{r@{}}{\footnotesize\emph{continued on next page}}\\
\endfoot
\bottomrule
\endlastfoot
Error perception & commission, invented content & \emph{``patient has headache, which becomes severe headache when she angles her head at 30 degrees''} \\
 & commission, misinterpretation & \emph{``patient was telling me that I started developing hypertension since my mother's death... it as the patient's mother died because of hypertension''} \\
 & omission of content & \emph{``it is leaving out actually the conceptual facts like patient has a broken MRI there and he has been treated conservatively''} \\
 & error patterns & \emph{``patient is travelling abroad in two weeks - matters; have a chocolate? - doesn't matter - AI can't tell''} \\
Workflow impact & correction tax & \emph{``it is more of a double work for me. I mean, which we start voice and then again, change it''} \\
 & time comparison & \emph{``See, if I see the patient if I update on my own and so I'll finish the consultation within five minutes... if I had to use these system, I'm using almost some 15 to 20 minutes''} \\
 & workflow adaptation & \emph{``I don't interrupt the patient, I let them express fully, then leading questions, examine, then dictate''} \\
 & processing delay & \emph{``it is an awkward moment because they don't know what we are doing... we just wait I also just wait''} \\
 & template alternative & \emph{``This is much more easier than this voice''} \\
 & dictation versus ambient & \emph{``if you split it and talk, it is working better. If you talk in continuity, then it's not picking up the exact boundaries''} \\
Trust dynamics & initial hope & \emph{``intention is very good. Plan is very good. But what we are facing problem with the execution''} \\
 & trust erosion & \emph{``almost it is error, 80\% of the committees being error''} \\
 & verification necessity & \emph{``six out of ten times. I need to review it''} \\
 & conditional trust & \emph{``If that's the case, then it would be fantastic. It will be quick. Summary will be quick and easy for the next video as well''} \\
Language and clinical context & multilingual & \emph{``It was able to pick up Bengali more better than Telugu''} \\
 & code-switching & \emph{``if I speak two words in English to words in Hindi words and Telugu, it doesn't work''} \\
 & regional accent & \emph{``South Bengal is different. Even if it is Telugu, Rayalaseema and everything is different''} \\
 & patient communication & \emph{``patient is having sugar. So it should get translated as diabetes''} \\
Implicit information & silent exam & \emph{``I don't spell it out to the patient that your left triceps is four by five''} \\
 & patient synthesis & \emph{``we just want like after walking or after some exertion, like in the form of walking or bicycling or climbing stairs''} \\
 & human assistant comparison & \emph{``It should be able to do whatever a trained orthopedic assistant is doing... they don't depend purely on my speech. They also look at my gestures. They look at the examination findings.''} \\
Professional standards & verbosity complaint & \emph{``if two countries are in MU, that is a diplomatic language... such words we don't need to be in more included into our system''} \\
 & crisp preference & \emph{``patient is diabetic... I will simply write diabetic 2. But if the system takes, it will give in two lines, same thing''} \\
 & synthesis expectation & \emph{``this voice command is not writing in medical language, not the way we write''} \\
 & medico-legal & \emph{``unless otherwise we document our deficit, whether it is before surgery after surgery, it's very easy to blame the surgeon''} \\
Patient interaction & face-time value & \emph{``I do not keep looking at the screen and the patient. It looks disconnected''} \\
Environment and infrastructure & hardware constraints & \emph{``patient is telling in low voice might be doesn't catch something. And it misinterprets with something some other word''} \\
 & IT infrastructure & \emph{``for printing and everything, it is taking almost 10 15 minutes... if there are no issues, it will save a lot of time''} \\
 & EMR integration & \emph{``most of the surgeries are not included in this. So we have to write a separate''} \\
 & acoustic environment & \emph{``if there is too much on the surroundings, yes, it can be different. But it is very silent... it pick up better''} \\
 & no workflow redesign & \emph{``by the time of execution only it should be 90\% perfect... what I felt 10\% only it has been being implemented''} \\
Practice organisation & volume model & \emph{``you need to give more time to the patient, less number of patients, 60 70 patients in a day. If you're seeing, say, 35 to the in a day, I think that gives adequate time...''} \\
 & referral pattern & \emph{``generally we get referred patients, so somebody takes history... they send it to us''} \\
 & speciality workflow & \emph{``Ambient listening sounds good, but the system is not intelligent enough to separate... even it sounds like medical terminology, it might not be relevant for me''} \\
 & follow-up and new-patient divide & \emph{``follow-up patients.. not at all the problem... first time patient is coming this is an issue''} \\
Patient accounts & non-linear history & \emph{``Suddenly I remember that I had to ask him regarding the postal operative symptoms... I'll be moving to the next symptom after moving to the next symptom, I'll be remember''} \\
 & excessive detail & \emph{``when we are taking the history of the patient, they will narrate all the things like they bend here, they went from one place to another place''} \\
 & last-minute disclosure & \emph{``suddenly, I have one more file will come out from somewhere''} \\
 & colloquial terms & \emph{``Jhinjhinnat or some burning sensation - we have to translate it to our terminology paresthesia''} \\
 & medication recall & \emph{``Not even a single patient can tell [medications correctly]... They will immediately take bottles... I need to Google search first what it is''} \\
 & stigma behaviour & \emph{``what we have just spoken, they are coming up with a better version... they will change the history, because they don't want to be labelled atypical''} \\
 & attender dynamics & \emph{``when patient is something and family member telling somebody. So again he's becoming double triple''} \\
\end{xltabular}
\twocolumn
\section{Interview guide}
\label{app:guide}

The semi-structured guide used in the interviews is provided below. Italicised prompts were used to encourage elaboration. Questions were not necessarily asked in this order or in every interview.

\paragraph{A. Background and clinical context}

\begin{itemize}[leftmargin=1.2em,itemsep=1pt,topsep=2pt,parsep=0pt]
\item Can you describe your role and clinical department?
\item Have you used ambient scribing for consultations before this system? \emph{If yes, what did you try, and was it real-time or post-consultation?}
\item In your speciality, is documentation typically done during or after consultations, and who is usually responsible?
\item What languages do you typically use with patients, and do you often switch between them?
\end{itemize}

\paragraph{B. First impressions and adoption}

\begin{itemize}[leftmargin=1.2em,itemsep=1pt,topsep=2pt,parsep=0pt]
\item What were your initial thoughts when using the system? \emph{What surprised you? What frustrated you?}
\item How has your usage changed over time?
\item What factors helped or hindered your adoption?
\item How did you first learn to use it, and did colleagues influence your decision to try it?
\item \emph{Was there a specific patient case where it worked well or failed?}
\end{itemize}

\paragraph{C. Workflow, usability and voice editing}

\begin{itemize}[leftmargin=1.2em,itemsep=1pt,topsep=2pt,parsep=0pt]
\item When in your clinic do you use the scribe, with every patient, only for complex cases, or based on time?
\item When do you start and stop it during a consultation?
\item How well does it fit your documentation routine?
\item How useful are copy-from-previous-note and voice-based update? \emph{Do you find it easier to edit by voice or manually?}
\item Does it save time or require extra effort?
\item How did you complete notes before, and has that changed?
\item How useful is access to prior documentation while using the scribe?
\end{itemize}

\paragraph{D. Multilingual and accent handling}

\begin{itemize}[leftmargin=1.2em,itemsep=1pt,topsep=2pt,parsep=0pt]
\item How accurately does it recognise your spoken language and accent? \emph{Are there phrases, dialects, or patient-side languages where it fails more often?}
\item Have you had issues when mixing languages or switching mid-sentence?
\item How important is multilingual support in your practice, and would you use the system if it supported only English?
\end{itemize}

\paragraph{E. Editing and note accuracy}

\begin{itemize}[leftmargin=1.2em,itemsep=1pt,topsep=2pt,parsep=0pt]
\item How accurate are the transcriptions for different parts of the note? \emph{Are errors more common in particular sections?}
\item Have you developed strategies to improve accuracy, such as speaking slowly or repeating keywords?
\item Are errors mostly wrong words, wrong placement, or missing content, and which do you most often correct?
\item How confident are you that it gets drug names, procedures and diagnoses right? \emph{Can you recall a case where it was wrong, or surprisingly right?}
\item How much time do you spend editing?
\item Is the note generally complete, or does it leave gaps?
\item How do you find the style, formatting and structure? \emph{Does it feel natural, too long, too short?}
\end{itemize}

\paragraph{F. Voice-based clinical orders}

\begin{itemize}[leftmargin=1.2em,itemsep=1pt,topsep=2pt,parsep=0pt]
\item Have you used voice to place laboratory, medication or referral orders, and how reliable is it?
\item Do you use the favourites list, and why or why not?
\item Do you review all orders before approval? \emph{What would make you more confident without reviewing each one?}
\item Have you experienced an error or near-miss in ordering?
\end{itemize}

\paragraph{G. Broader effects on practice}

\begin{itemize}[leftmargin=1.2em,itemsep=1pt,topsep=2pt,parsep=0pt]
\item Has the system reduced your after-hours work?
\item Does it help you be more present with patients, or do you feel distracted during consultations?
\item Does it reduce cognitive load or add complexity? \emph{On a busy day, help or burden?}
\item When you see the same patient again, does a detailed summary from the last visit help?
\end{itemize}

\paragraph{H. Evaluation and feedback}

\begin{itemize}[leftmargin=1.2em,itemsep=1pt,topsep=2pt,parsep=0pt]
\item What do you find most helpful about the system, and what are the main frustrations?
\item What one thing would most improve your experience?
\item Would you recommend it to others?
\item What would make this a system you could not work without?
\item What do you think patients make of you using it?
\end{itemize}

\end{document}